\documentclass[11pt]{article}
\usepackage[utf8]{inputenc}
\usepackage[authoryear]{natbib}
\usepackage[a4paper]{geometry}
\usepackage[title]{appendix}
\usepackage{xcolor}
\usepackage{setspace}
\usepackage{algorithm}
\usepackage{algpseudocode}
\usepackage{tikz}
\usetikzlibrary{positioning, fit, backgrounds, arrows.meta}
\algrenewcommand\algorithmicrequire{\textbf{Input:}}
\algrenewcommand\algorithmicensure{\textbf{Output:}}
\usepackage[unicode=true, hidelinks]{hyperref}

\usepackage{amsmath}
\usepackage{mathtools}
\mathtoolsset{showonlyrefs=true}

\usepackage{amsfonts}
\usepackage{amssymb}
\usepackage{bbm}
\usepackage{graphicx}
\graphicspath{{figures_artfimax/}}
\usepackage{booktabs, multirow, longtable}
\usepackage{tabularx}
\usepackage{array}
\usepackage{makecell}
\usepackage{pifont}
\usepackage{amsthm}
\theoremstyle{plain}

\newtheorem{example}{Example}
\usepackage{url}
\usepackage{comment}
\usepackage{subcaption}
\usepackage{placeins}
\numberwithin{equation}{section}

\title{Probabilistic forecasting with exogenous predictors and tempered fractional dynamics}

\author{Author list to be determined}
\author{
Feng Li\textsuperscript{1,$*$}
\and
Matias Quiroz\textsuperscript{2,3}
\and
Zixuan Wang\textsuperscript{2}
}

\date{}

\begin{document}

\maketitle

\footnotetext[1]{Guanghua School of Management, Peking University, Beijing, China.}
\footnotetext[2]{School of Mathematical and Physical Sciences, University of Technology Sydney, Sydney, NSW, Australia.}
\footnotetext[3]{Human Technology Institute, University of Technology Sydney, Sydney, NSW, Australia.}

\begingroup
\renewcommand{\thefootnote}{\fnsymbol{footnote}}
\footnotetext[1]{Corresponding author. Email: \texttt{feng.li@gsm.pku.edu.cn}.}
\endgroup

\begin{abstract}

Autoregressive tempered fractionally integrated moving average (ARTFIMA) models capture persistent dependence over intermediate horizons without imposing genuine long memory at arbitrarily long lags. We extend ARTFIMA to accommodate exogenous predictors and seasonal autoregressive and moving-average components. In the resulting ARTFIMA-X model, predictor effects propagate through the inverse dynamic filter. We derive multi-step Gaussian predictive distributions
and develop conditional Gaussian maximum-likelihood
estimation with analytical profiling of the predictor coefficients and the
innovation variance. We also introduce AutoARTFIMA and
AutoARTFIMA-X procedures for automatic selection of
regular and seasonal model orders. Model selection uses a stepwise Akaike information criterion search, with an optional forecast-based procedure using the continuous ranked probability score and a one-standard-error rule to
favour more parsimonious models. We provide an open-source Python implementation and illustrate the usefulness of tempered fractional dynamics, dynamically propagated predictor effects, and automatic model-order selection in two forecasting applications:
aggregated retail sales from the M5 Forecasting Competition
and Victorian electricity demand.

\end{abstract}

\section{Introduction}
\label{sec:introduction}

Forecasting time series in areas such as economics, energy and
retail demand often requires capturing serial dependence and
explaining additional variation through exogenous predictors.
Autoregressive moving average (ARMA) models and their
integrated and seasonal extensions provide a widely used
framework for modelling temporal dependence \citep{box2015time},
while extensions with exogenous predictors allow additional
sources of variation to be incorporated
\citep{HyndmanRJ2021ForecastingPrinciples}. Their practical success has been facilitated by automatic
procedures for model identification and estimation, most
notably the AutoARIMA algorithm of
\citet{HyndmanRJ2008AutomaticTime}.
However, conventional low-order ARMA dynamics may be
insufficiently flexible to capture persistent dependence,
while higher-order specifications can be less parsimonious.

A parsimonious alternative is the autoregressive fractionally
integrated moving average (ARFIMA) model
\citep{granger1980introduction,hosking1981frac}, which extends
integer differencing to fractional orders. For positive
fractional differencing parameters in the stationary
long-memory range, ARFIMA models imply autocovariances that
decay polynomially, allowing dependence to persist even at
arbitrarily distant lags. Although this may be appropriate
in some applications, genuine long memory need not be a
suitable assumption. In practice, dependence may
instead be persistent over intermediate lags but decay more
rapidly at longer horizons. The autoregressive tempered
fractionally integrated moving average (ARTFIMA) model
accommodates this behaviour by introducing an exponential
tempering parameter into the fractional differencing
operator \citep{Meerschaert2014tempered,sabzikar2019parameter}.
The resulting process exhibits \textit{semi-long memory},
allowing persistent dependence over a range of lags while
ensuring that autocovariances eventually decay sufficiently
rapidly to be absolutely summable. Thus, ARTFIMA provides a
flexible framework for modelling persistent dependence
without imposing genuine long memory indefinitely.

A further consideration in forecasting is how exogenous
predictors enter the dynamic model. A common approach is
dynamic linear regression (DLR), in which the response is
expressed as a linear combination of predictors plus a
serially dependent error process
\citep{pankratz2012forecasting}. \citet{goodwin2026dynamic}
consider this formulation with ARTFIMA errors. An
alternative, which we consider in this paper, is to introduce
exogenous predictors directly into the dynamic equation.
We refer to this formulation as ARTFIMA-X. Unlike in DLR, the effects of exogenous predictors propagate through the inverse dynamic filter and can
extend over multiple periods, with their duration and
seasonal patterns governed by the model dynamics.

In this paper, we develop a practical probabilistic
forecasting framework for ARTFIMA-X models, building on
the principle of automatic model-order selection underlying
AutoARIMA \citep{HyndmanRJ2008AutomaticTime}. Our contributions are threefold. First, we
extend the ARTFIMA formulation to accommodate exogenous
predictors and seasonal autoregressive and moving-average
components, allowing persistent dependence, seasonal
dynamics and dynamically propagated predictor effects
within a unified model. Second, we derive multi-step Gaussian predictive distributions given the observed history and known future exogenous predictors, and develop Gaussian maximum-likelihood estimation conditional on the observed exogenous predictors and specified initial conditions. By analytically profiling out the predictor coefficients and innovation variance, we reduce the numerical optimisation to the time-series parameters. Third, we introduce AutoARTFIMA and AutoARTFIMA-X
procedures for automatic selection of regular and seasonal
autoregressive and moving-average orders. These use a
stepwise search based on the Akaike information criterion
(AIC; \citealp{akaike1974new}), with an optional forecast-based
selection procedure using the continuous ranked probability
score (CRPS; \citealp{GneitingT2007StrictlyProper}) and a
one-standard-error rule to favour more parsimonious models. The methods
are implemented in an open-source Python
package.\footnote{\url{https://github.com/feng-li/ARTFIMAX}.} 

We assess forecasting performance in two applications
using rolling-origin evaluations: aggregated retail sales
from the M5 Forecasting Competition
\citep{MakridakisS2022M5Competition} and electricity demand
in Victoria, Australia. In the M5 application, AutoARTFIMA
improves on AutoARIMA at most aggregation levels when
neither model uses exogenous predictors, while AutoARTFIMA-X
achieves further improvements when calendar predictors are
incorporated. A fixed-order comparison with identical
predictors also favours tempered fractional over integer
differencing in terms of overall forecasting performance.
In the electricity application, incorporating tempered
fractional dynamics improves forecasting performance
irrespective of how the exogenous predictors enter the
dynamic model. Further improvements are obtained by introducing
predictors directly into the dynamic equation rather
than into the regression mean, as in the dynamic
linear regression formulation. Among the automatic methods, AutoARTFIMA-X with forecast-based order selection substantially outperforms
its AIC-based counterpart and also improves on
AutoARIMA-X with a dynamic linear regression formulation
using the same exogenous predictors.

The remainder of the paper is organised as follows.
Section~\ref{sec:model} introduces the ARTFIMA-X model and
its forecasting methodology. Section~\ref{sec:estimation}
presents conditional Gaussian maximum-likelihood estimation
and automatic order selection.
Section~\ref{sec:applications} evaluates the methods using
the retail sales and electricity demand applications.
Section~\ref{sec:conclusions} concludes. Additional derivations and empirical results are provided in the supplementary material. Equations, sections and other numbered results in the main text are referenced as (1.1), Section~1, etc., while those in the supplementary material use the prefix S, as in (S1.1) and Section~S1.

\section{ARTFIMA-X models and probabilistic forecasting}
\label{sec:model}

\subsection{The seasonal ARTFIMA-X model}
\label{subsec:artfimax}

Let $y_t\in\mathbb{R}$ denote the response at time $t$ and let
$\mathbf{x}_t=(x_{1t},\ldots,x_{mt})^\top\in\mathbb{R}^m$ denote a vector
of exogenous predictors. We consider the seasonal ARTFIMA-X model
\begin{align}
    \phi_p(B)\Phi_P(B^s)\Delta^{d,\lambda}(B)y_t
    &=\mathbf{x}_t^\top\boldsymbol{\beta}
      +\psi_q(B)\Theta_Q(B^s)\varepsilon_t,
    \qquad
    \varepsilon_t\overset{\mathrm{iid}}{\sim}N(0,\sigma_\varepsilon^2),
    \label{eq:artfimax_model}
\end{align}
where $\boldsymbol{\beta}\in\mathbb{R}^m$ is a vector of regression
coefficients, $\sigma_\varepsilon^2$ is the innovation variance,
$B$ is the lag operator ($B^jy_t=y_{t-j}$), and $s$ is the
seasonal period. The distributional assumption on the
innovations $\varepsilon_t$ in \eqref{eq:artfimax_model} is conditional on the entire
sequence of exogenous predictors. The regular and seasonal autoregressive and
moving-average polynomials in \eqref{eq:artfimax_model} are
\begin{equation}
\label{eq:artfimax_polynomials}
\begin{aligned}
    \phi_p(B)&=1-\sum_{j=1}^p\phi_jB^j,
    &\psi_q(B)&=1+\sum_{j=1}^q\psi_jB^j,\\
    \Phi_P(B^s)&=1-\sum_{j=1}^P\Phi_jB^{sj},
    &\Theta_Q(B^s)&=1+\sum_{j=1}^Q\Theta_jB^{sj},
\end{aligned}
\end{equation}
where $(p,q)$ and $(P,Q)$ are the regular and seasonal
autoregressive and moving-average orders, respectively.
The tempered fractional differencing operator is defined by
\citep{sabzikar2019parameter}
\begin{align}
    \Delta^{d,\lambda}(B)
    &=(1-e^{-\lambda}B)^d
      =\sum_{j=0}^\infty\delta_jB^j,
    &\delta_j&=(-1)^j\binom{d}{j}e^{-\lambda j},
    \label{eq:artfimax_tempered_operator}
\end{align}
where $d$ is the fractional differencing parameter,
$\lambda>0$ is the tempering parameter, and $\delta_0=1$.
The exponential factor in \eqref{eq:artfimax_tempered_operator}
attenuates the fractional coefficients at long lags,
producing the semi-long-memory dependence structure of
ARTFIMA models
\citep{Meerschaert2014tempered,sabzikar2019parameter}.
The non-seasonal ARTFIMA-X model is recovered when $P=Q=0$,
while setting $d=0$ yields a seasonal ARMA model with
exogenous predictors. Setting $\lambda=0$ gives the
untempered seasonal ARFIMA-X formulation
(see \citealp{charfeddine2023modeling} for a non-seasonal
special case), which reduces to a seasonal ARIMA model
with exogenous predictors when $d$ is a non-negative
integer. Removing the exogenous predictors and seasonal
components from the untempered formulation further
recovers the conventional ARFIMA model
\citep{granger1980introduction,hosking1981frac},
for which $|d|<1/2$ ensures stationarity and invertibility
under the usual conditions on the AR and MA polynomials.
For given orders $(p,q,P,Q)$, let $\boldsymbol{\theta}$
collect $\boldsymbol{\beta}$, the coefficients of the lag
polynomials in \eqref{eq:artfimax_polynomials}, $(d,\lambda)$,
and $\sigma_\varepsilon^2$.

Define the combined filters
\begin{align}
    \Pi(B)&=\phi_p(B)\Phi_P(B^s)\Delta^{d,\lambda}(B),
    &\Psi(B)&=\psi_q(B)\Theta_Q(B^s).
    \label{eq:artfimax_filters}
\end{align}
Equation~\eqref{eq:artfimax_model} can then be written as
\begin{align}
    \Pi(B)y_t
    &=\mathbf{x}_t^\top\boldsymbol{\beta}
      +\Psi(B)\varepsilon_t.
    \label{eq:artfimax_compact}
\end{align}
For $\lambda>0$, the coefficients $\delta_j$ of the
tempered fractional differencing operator in
\eqref{eq:artfimax_tempered_operator}, as well as those
of its inverse, are absolutely summable for any real
$d$ \citep{sabzikar2019parameter}. Consequently, the
fractional component imposes no additional restrictions
on causality or invertibility. Under the usual causality
condition $\phi_p(z)\Phi_P(z^s)\neq0$ for $|z|\leq1$, \eqref{eq:artfimax_compact} can be written as
\begin{align}
    y_t
    &=\Pi(B)^{-1}
      \bigl(\mathbf{x}_t^\top\boldsymbol{\beta}\bigr)
      +\Pi(B)^{-1}\Psi(B)\varepsilon_t.
    \label{eq:artfimax_decomposition}
\end{align}
The innovation-driven component
$\Pi(B)^{-1}\Psi(B)\varepsilon_t$ in
\eqref{eq:artfimax_decomposition} is therefore causal
and stationary, since the innovations are iid Gaussian
and the coefficients of the filter
$\Pi(B)^{-1}\Psi(B)$ are absolutely summable under
the stated causality condition. Invertibility of this component
additionally requires
$\psi_q(z)\Theta_Q(z^s)\neq0$ for $|z|\leq1$.
The presence of exogenous predictors does not alter
the causality and invertibility conditions for the
innovation-driven component. Although the response
itself need not be stationary when the predictors
induce a time-varying mean, its second moments
conditional on the predictor history remain uniformly
bounded if the predictors are uniformly bounded.
Specifically, letting
$\mathbf{X}_{\leq t}=\{\mathbf{x}_s:s\leq t\}$,
we have
\begin{align*}
    \sup_t\|\mathbf{x}_t\|<\infty
    \quad\Longrightarrow\quad
    \sup_t\mathbb{E}(y_t^2|\mathbf{X}_{\leq t})<\infty,
\end{align*}
since the coefficients of the filters $\Pi(B)^{-1}$
and $\Pi(B)^{-1}\Psi(B)$ are absolutely summable.

\begin{figure}[h]
    \centering
    \includegraphics[width=0.90\textwidth]{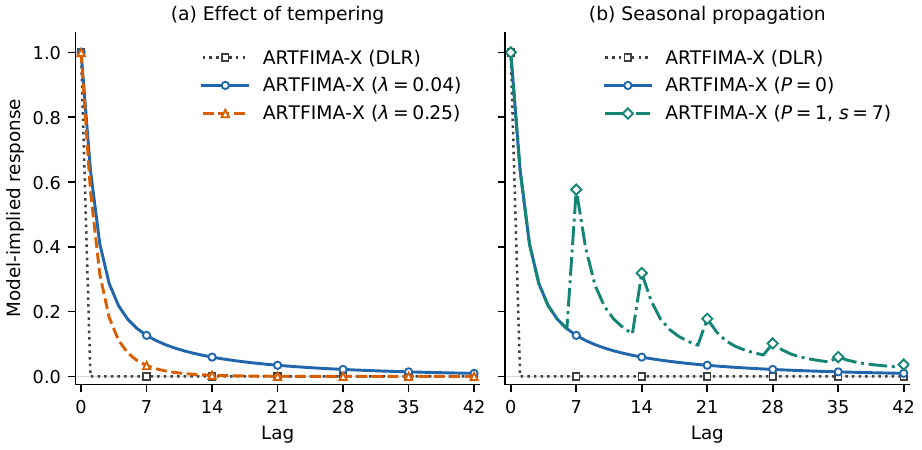}
\caption{Response to a unit predictor pulse at lag zero,
with $\beta=1$, $\phi_1=0.3$, $d=0.35$ and no MA terms
or innovation shocks.
(a) Effect of tempering: $\lambda=0.04$ and $0.25$,
with $P=Q=0$.
(b) Seasonal propagation: $\lambda=0.04$,
comparing $P=Q=0$ with $P=1$, $\Phi_1=0.45$,
$s=7$ and $Q=0$.}
        \label{fig:artfimax_predictor_response}
\end{figure}

The ARTFIMA-X formulation differs from dynamic linear
regression (DLR) with ARTFIMA errors
\citep{goodwin2026dynamic} in how exogenous predictors
enter the model. We refer to the latter formulation
as ARTFIMA-X (DLR), in which the predictors enter the
response directly,
$y_t=\mathbf{x}_t^\top\boldsymbol{\beta}+\eta_t$,
while the dynamic filter operates on the error process,
$\Pi(B)\eta_t=\Psi(B)\varepsilon_t$. In contrast, in ARTFIMA-X the predictors enter the dynamic equation itself, so their effects propagate
through the inverse dynamic filter and can extend
over multiple periods. The tempering parameter and
seasonal autoregressive components govern the
decay and timing of these effects. Figure~\ref{fig:artfimax_predictor_response}
illustrates this distinction using the response to a unit
pulse in one predictor. In ARTFIMA-X (DLR), the effect is contemporaneous, whereas in ARTFIMA-X it propagates through the inverse
dynamic filter. Panel (a) shows that, in ARTFIMA-X,
the effect of a predictor pulse decays more slowly
for smaller values of the tempering parameter.
Panel (b) illustrates how seasonal autoregression
introduces recurring peaks in the predictor response
at seasonal lags, with their magnitude diminishing
over time.

\subsection{Multi-step probabilistic forecasting}
\label{subsec:forecasting}

We construct forecasts from origin $T$ for horizons $1,\ldots,h$.
Let $\mathcal{F}_T$ denote the information available at that origin,
including the observed response and predictor histories. Throughout
this subsection, the model parameters $\boldsymbol{\theta}$ are treated
as fixed and the future predictor path is assumed known, as in our
empirical applications. A detailed derivation and an illustrative
three-step forecasting example are provided in
Section~\ref{sec:supp_forecasting}.

Expanding the combined filters in
\eqref{eq:artfimax_filters} gives
\begin{align}
    \Pi(B)&=\sum_{j=0}^\infty\pi_jB^j,
    &\Psi(B)&=\sum_{j=0}^{q+sQ}\xi_jB^j,
    \qquad \pi_0=\xi_0=1.
    \label{eq:pi_expansion}
\end{align}
The coefficients $\pi_j$ are obtained by convolving the
regular and seasonal autoregressive polynomial coefficients
with the tempered fractional coefficients $\delta_j$ in
\eqref{eq:artfimax_tempered_operator}, while the coefficients
$\xi_j$ are obtained by multiplying the regular and seasonal
moving-average polynomials in
\eqref{eq:artfimax_polynomials}.
Using \eqref{eq:pi_expansion}, \eqref{eq:artfimax_compact} can be written as
\begin{align}
    y_t
    &=\mathbf{x}_t^\top\boldsymbol{\beta}
      -\sum_{j=1}^\infty\pi_j y_{t-j}
      +\sum_{j=0}^{q+sQ}\xi_j\varepsilon_{t-j}.
    \label{eq:artfimax_forecast_recursion}
\end{align}
Although \eqref{eq:artfimax_forecast_recursion} involves
infinitely many autoregressive coefficients, these are
determined by only $p+P+2$ parameters. Thus, the model
can parsimoniously accommodate infinite-order autoregressive
dynamics without requiring an infinite-dimensional parameter space, as in the corresponding unrestricted AR($\infty$)
specification.

To construct the joint predictive distribution of
$Y_{T+1},\ldots,Y_{T+h}$, we distinguish
three groups of quantities. First, historical responses $y_t$
and innovations $\varepsilon_t$, at times $t\leq T$, contribute
through the vectors $\mathbf{b}_{y,T}$ and
$\mathbf{b}_{\varepsilon,T}$, respectively, defined below.
Second, within-horizon responses $Y_{T+r}$ and innovations
$\varepsilon_{T+r}$, for $r=1,\ldots,h$, are collected in
$\mathbf{Y}_{T,h}=(Y_{T+1},\ldots,Y_{T+h})^\top$ and
$\boldsymbol{\varepsilon}_{T,h}
=(\varepsilon_{T+1},\ldots,\varepsilon_{T+h})^\top$,
respectively. Third, the known future predictors enter
through the $h\times m$ matrix $\mathbf{X}_{T,h}$,
whose $r$th row is $\mathbf{x}_{T+r}^\top$,
$r=1,\ldots,h$.

The historical contribution vectors
$\mathbf{b}_{y,T},\mathbf{b}_{\varepsilon,T}
\in\mathbb{R}^h$ have $r$th elements
\begin{align}
    b_{y,T}^{(r)}
    &=\sum_{j=r}^\infty\pi_j y_{T+r-j},
    &b_{\varepsilon,T}^{(r)}
    &=\sum_{j=r}^{q+sQ}\xi_j\varepsilon_{T+r-j},
    \qquad r=1,\ldots,h,
    \label{eq:historical_terms}
\end{align}
where an empty sum is understood to be zero.
The historical innovations are recovered recursively
from the observed history under the invertibility
condition stated in Section~\ref{subsec:artfimax}.
Next, the coefficients multiplying within-horizon
responses and innovations are collected in the
$h\times h$ lower-triangular Toeplitz matrices
$\mathbf{P}_h$ and $\mathbf{Q}_h$, respectively,
with entries
\begin{align}
    (\mathbf{P}_h)_{rc}&=
    \begin{cases}
        \pi_{r-c}, & r\geq c,\\
        0, & r<c,
    \end{cases}
    &
    (\mathbf{Q}_h)_{rc}&=
    \begin{cases}
        \xi_{r-c}, & 0\leq r-c\leq q+sQ,\\
        0, & \text{otherwise},
    \end{cases}
    \label{eq:forecast_matrices}
\end{align}
for $r,c=1,\ldots,h$. Both matrices have unit
diagonals, since $\pi_0=\xi_0=1$. Finally, the known
future predictors contribute through
$\mathbf{X}_{T,h}\boldsymbol{\beta}$, whose $r$th element
is $\mathbf{x}_{T+r}^\top\boldsymbol{\beta}$.
Combining these three contributions gives the
stacked forecasting system
\begin{align}
    \mathbf{P}_h\mathbf{Y}_{T,h}
    &=\mathbf{X}_{T,h}\boldsymbol{\beta}
      -\mathbf{b}_{y,T}
      +\mathbf{b}_{\varepsilon,T}
      +\mathbf{Q}_h\boldsymbol{\varepsilon}_{T,h}.
    \label{eq:forecast_system}
\end{align}

Equation~\eqref{eq:forecast_system} separates
the contributions of known future predictors,
historical responses and innovations
from the uncertainty arising from within-horizon
innovations. Since $\mathbf{P}_h$
is lower triangular with unit diagonal, it is
nonsingular. Conditional on the information at
origin $T$, the known future predictors and the
model parameters, the within-horizon innovations
are independent Gaussian variables with covariance
$\sigma_\varepsilon^2\mathbf{I}_h$, under the assumed
exogeneity of the predictors. Solving
\eqref{eq:forecast_system} therefore gives
the joint predictive distribution
\begin{align}
    \mathbf{Y}_{T,h}\mid
       \mathcal{F}_T,\mathbf{X}_{T,h},\boldsymbol{\theta}
    &\sim N_h\bigl(\boldsymbol{\mu}_{T,h},
                     \boldsymbol{\Sigma}_{T,h}\bigr),
    \label{eq:conditional_forecast_distribution}
\end{align}
where the predictive mean and covariance are
\begin{align}
    \boldsymbol{\mu}_{T,h}
    &=\mathbf{P}_h^{-1}
      \bigl(\mathbf{X}_{T,h}\boldsymbol{\beta}
            -\mathbf{b}_{y,T}
            +\mathbf{b}_{\varepsilon,T}\bigr),
    \label{eq:forecast_mean}\\
    \boldsymbol{\Sigma}_{T,h}
    &=\sigma_\varepsilon^2
      \mathbf{P}_h^{-1}\mathbf{Q}_h\mathbf{Q}_h^\top
      \mathbf{P}_h^{-\top}.
    \label{eq:forecast_covariance}
\end{align}
The predictive mean depends on the future predictor
path and historical responses and innovations, while
the covariance captures joint uncertainty across
forecast horizons arising from within-horizon
innovations. In particular, the marginal
forecast at horizon $r$ is Gaussian with mean
$\mu_{T,h}^{(r)}$ and variance
$(\boldsymbol{\Sigma}_{T,h})_{rr}$.
These distributions provide point forecasts,
prediction intervals and the probabilistic scores
used in automatic model selection.

The predictive distribution in
\eqref{eq:conditional_forecast_distribution} assumes
an infinite observed history and fixed parameters.
In practice, the historical innovations are recovered
using an initialisation rule, and the infinite-order
filter in \eqref{eq:pi_expansion} is truncated at a
finite lag. Forecasts use fitted parameters and
therefore do not incorporate parameter uncertainty.
The predictive mean and covariance are evaluated
through triangular solves rather than explicit matrix
inversion. Estimation and automatic model selection
are discussed in Section~\ref{sec:estimation}.

\section{Estimation and automatic model selection}
\label{sec:estimation}

\subsection{Conditional Gaussian maximum-likelihood estimation}
\label{subsec:conditional_mle}

For given regular and seasonal orders $(p,q,P,Q)$, we
estimate the parameters of the ARTFIMA-X model in
\eqref{eq:artfimax_model} by maximising the Gaussian
log-likelihood conditional on the observed exogenous
predictors and specified initial conditions.
We profile out the regression coefficients and
innovation variance analytically, thereby reducing
the numerical optimisation to the time-series
parameters.

Let
$\boldsymbol{\gamma}$ collect the regular and seasonal AR and MA
coefficients together with $(d,\lambda)$, so that
$\boldsymbol{\theta}=(\boldsymbol{\gamma},\boldsymbol{\beta},
\sigma_\varepsilon^2)$ denotes the full parameter vector.
For observations $y_1,\ldots,y_T$ and the corresponding exogenous
predictors, truncate the expansion of $\Pi(B)$ in
\eqref{eq:pi_expansion} at lag $L\geq p+sP$, writing
$\Pi_L(B)=\sum_{j=0}^L\pi_j B^j$. Using the recursion in
\eqref{eq:artfimax_forecast_recursion}, we compute
approximations $e_t(\boldsymbol{\gamma},\boldsymbol{\beta})$
to the theoretical innovations $\varepsilon_t$ by
truncating the infinite-order filter at lag $L$
and initialising pre-sample responses and innovations
to zero. Specifically, with $\xi_0 = 1$,
\begin{align}
    e_t(\boldsymbol{\gamma},\boldsymbol{\beta})
    &=\sum_{j=0}^{\min(L,t-1)}\pi_j y_{t-j}
      -\mathbf{x}_t^\top\boldsymbol{\beta}
      -\sum_{j=1}^{\min(q+sQ,t-1)}\xi_j
         e_{t-j}(\boldsymbol{\gamma},\boldsymbol{\beta}),
    \qquad t=1,\ldots,T.
    \label{eq:conditional_innovations}
\end{align}
The coefficients $\pi_j$ and $\xi_j$ are evaluated
at the candidate parameter vector $\boldsymbol{\gamma}$,
using the constructions described following
\eqref{eq:pi_expansion}. 
Let $b$ denote the number of initial observations
excluded from the likelihood to mitigate the effects
of pre-sample initialisation and the limited observed
history available when computing the early innovations,
so that $n=T-b$ is the number of likelihood contributions.
Conditioning on the observed exogenous predictors,
using the specified pre-sample values and excluding
the first $b$ observations from the likelihood
contributions, we obtain the conditional Gaussian
log-likelihood
\begin{align}
    \ell_c(\boldsymbol{\theta})
    &=-\frac{n}{2}\log(2\pi\sigma_\varepsilon^2)
      -\frac{1}{2\sigma_\varepsilon^2}
        \sum_{t=b+1}^T
        e_t(\boldsymbol{\gamma},\boldsymbol{\beta})^2.
    \label{eq:conditional_loglik}
\end{align}
The first $b$ observations still enter the innovation recursion
in \eqref{eq:conditional_innovations}, but their corresponding
innovations do not contribute directly to
\eqref{eq:conditional_loglik}. The log-likelihood in \eqref{eq:conditional_loglik}
approximates the exact finite-sample Gaussian log-likelihood
of the responses, conditional on the exogenous predictors.
The approximation arises from truncating the infinite-order
filter at lag $L$, initialising unobserved pre-sample
responses and innovations to zero, and excluding the
first $b$ observations from the likelihood contributions.

The structure of the conditional Gaussian log-likelihood
in \eqref{eq:conditional_loglik} allows the regression
coefficients $\boldsymbol{\beta}$ and innovation variance
$\sigma_\varepsilon^2$ to be profiled out analytically
for fixed time-series parameters $\boldsymbol{\gamma}$.
This reduces the numerical optimisation to
$\boldsymbol{\gamma}$ alone. To derive the profiled estimates, for each $\boldsymbol{\gamma}$ define the transformed response and predictors by
\begin{align}
    \widetilde y_t(\boldsymbol{\gamma})
    &=\bigl[\Psi(B)^{-1}\Pi_L(B)y\bigr]_t,
    &\widetilde{\mathbf{x}}_t(\boldsymbol{\gamma})
    &=\bigl[\Psi(B)^{-1}\mathbf{x}\bigr]_t,
    \label{eq:conditional_transformed_data}
\end{align}
where the inverse MA filter is applied recursively with zero pre-sample values, componentwise for the predictors.
The resulting innovations satisfy
$e_t(\boldsymbol{\gamma},\boldsymbol{\beta})
=\widetilde y_t(\boldsymbol{\gamma})
-\widetilde{\mathbf{x}}_t(\boldsymbol{\gamma})^\top
\boldsymbol{\beta}$.
Provided the transformed predictor matrix has full
column rank, the profiled regression and variance
estimates are
\begin{align}
    \widehat{\boldsymbol{\beta}}(\boldsymbol{\gamma})
    &=\left(\sum_{t=b+1}^T
          \widetilde{\mathbf{x}}_t(\boldsymbol{\gamma})
          \widetilde{\mathbf{x}}_t(\boldsymbol{\gamma})^\top
          \right)^{-1}
      \sum_{t=b+1}^T
          \widetilde{\mathbf{x}}_t(\boldsymbol{\gamma})
          \widetilde y_t(\boldsymbol{\gamma}),
    \label{eq:conditional_beta_profile}\\
    \widehat\sigma_\varepsilon^2(\boldsymbol{\gamma})
    &=\frac{1}{n}\sum_{t=b+1}^T
      \bigl(
          \widetilde y_t(\boldsymbol{\gamma})
          -\widetilde{\mathbf{x}}_t(\boldsymbol{\gamma})^\top
          \widehat{\boldsymbol{\beta}}(\boldsymbol{\gamma})
       \bigr)^2.
    \label{eq:conditional_variance_profile}
\end{align}
When no exogenous predictors are included, the regression
terms are omitted. Substituting these estimates into
\eqref{eq:conditional_loglik} gives the profiled log-likelihood
\begin{align}
    \ell_{c,p}(\boldsymbol{\gamma})
    &=-\frac{n}{2}\left\{
       \log\bigl(2\pi\widehat\sigma_\varepsilon^2
            (\boldsymbol{\gamma})\bigr)+1\right\},
    \label{eq:conditional_profile_loglik}
\end{align}
which is maximised numerically over $\boldsymbol{\gamma}$.

To evaluate the profiled log-likelihood for a given
$\boldsymbol{\gamma}$, we first compute the coefficients
$\pi_0,\ldots,\pi_L$ of $\Pi_L(B)$ using
\eqref{eq:pi_coefficients}. The convolution
$\sum_{j=0}^{\min(L,t-1)}\pi_j y_{t-j}$ appearing in
\eqref{eq:conditional_innovations} is then evaluated
efficiently using the fast Fourier transform (FFT;
\citealp{cooley1965algorithm}). The transformed response
and predictors are subsequently computed using
\eqref{eq:conditional_transformed_data}, and the
regression estimate in \eqref{eq:conditional_beta_profile}
is obtained using a QR factorisation.
The resulting profiled log-likelihood in
\eqref{eq:conditional_profile_loglik} is maximised
using L-BFGS-B \citep{byrd1995limited} with multiple
starting values and gradients computed via automatic
differentiation using JAX \citep{bradbury2018jax}.
In the numerical optimisation, reflection-coefficient
parameterisations impose the usual causality and
invertibility conditions on the regular and seasonal
AR and MA polynomials; $d$ is constrained to $[-2,2]$ and $\lambda$
is constrained to be positive.
In our implementation, we use $b=8s$ (eight seasonal
cycles) to mitigate the effects of pre-sample
initialisation and set the truncation lag of the
infinite-order filter to $L=T$.
Throughout our empirical analyses, for each model fit,
the response and exogenous predictors are centred and
scaled, with constant and linearly dependent predictors
removed. All preprocessing is based on the corresponding
training observations only.

Despite the use of FFT-based convolution and analytical
profiling, estimation may be computationally demanding
for ultra-long time series. Since profiling requires
recomputing parameter-dependent summary statistics
over the full dataset, an alternative is to jointly
estimate all parameters through stochastic optimisation
\citep{robbins1951stochastic} using data subsampling.
\citet{quiroz2026stabilised} propose a computationally
efficient, unbiased subsampling-based gradient estimator
for recursive likelihood models, which can be applied
to the unprofiled conditional log-likelihood in
\eqref{eq:conditional_loglik}.

\subsection{Automatic model-order selection}
\label{subsec:automatic_selection}

We develop two procedures for automatically selecting the
regular and seasonal autoregressive and moving-average orders
$(p,q,P,Q)$: AutoARTFIMA for the ARTFIMA model
\citep{sabzikar2019parameter} and AutoARTFIMA-X for the
ARTFIMA-X model introduced in this paper. Both procedures
offer two approaches to order selection: a stepwise search
based on the Akaike information criterion (AIC;
\citealp{akaike1974new}), following the principle underlying
AutoARIMA \citep{HyndmanRJ2008AutomaticTime}, and a
forecast-based approach that directly targets
out-of-sample forecasting performance.

For each candidate order,
the fractional differencing parameter $d$ and tempering
parameter $\lambda$ are estimated alongside the other
model parameters. Let $\mathbf{o}=(p,q,P,Q)$ denote a
candidate order, and let $\widehat{\boldsymbol{\theta}}_{\mathbf{o}}$
be the corresponding conditional maximum-likelihood
estimate obtained using the procedure in
Section~\ref{subsec:conditional_mle}. The AIC is
\begin{align}
    \operatorname{AIC}(\mathbf{o})
    &=-2\ell_c(\widehat{\boldsymbol{\theta}}_{\mathbf{o}})
      +2k(\mathbf{o}),
    &k(\mathbf{o})&=p+q+P+Q+m+3,
    \label{eq:artfimax_aic}
\end{align}
where the parameter count includes the regular and seasonal
AR and MA coefficients, $m$ regression coefficients for
the exogenous predictors, $d$, $\lambda$ and
$\sigma_\varepsilon^2$. The same pre-sample initialisation,
number $b$ of excluded observations and truncation lag $L$
are used for all candidate orders.  The stepwise procedure starts by evaluating four candidate
orders: $(2,2,1,1)$, $(0,0,0,0)$, $(1,0,1,0)$ and
$(0,1,0,1)$, subject to the specified order bounds.
Starting from the candidate with the smallest AIC, it
considers neighbouring orders by increasing or decreasing
the seasonal AR and MA orders individually or jointly
within the pair $(P,Q)$, followed by corresponding changes
within the regular AR and MA pair $(p,q)$.
Each improvement in AIC restarts the search from the
newly selected order. Previously evaluated orders are
cached, and the search stops when no neighbouring order
improves AIC or the maximum number of candidate models
has been evaluated (94 by default). Thus, the procedure reduces the computational cost of
order selection by avoiding an exhaustive search.
 Because the search is greedy,
it does not guarantee the global AIC minimum.
The selected candidate supplies the fitted parameters
for the predictive distribution in
\eqref{eq:conditional_forecast_distribution}.
Further details are provided in
Algorithm~\ref{alg:supp_stepwise_aic} in Section~\ref{subsec:supp_stepwise_aic}.

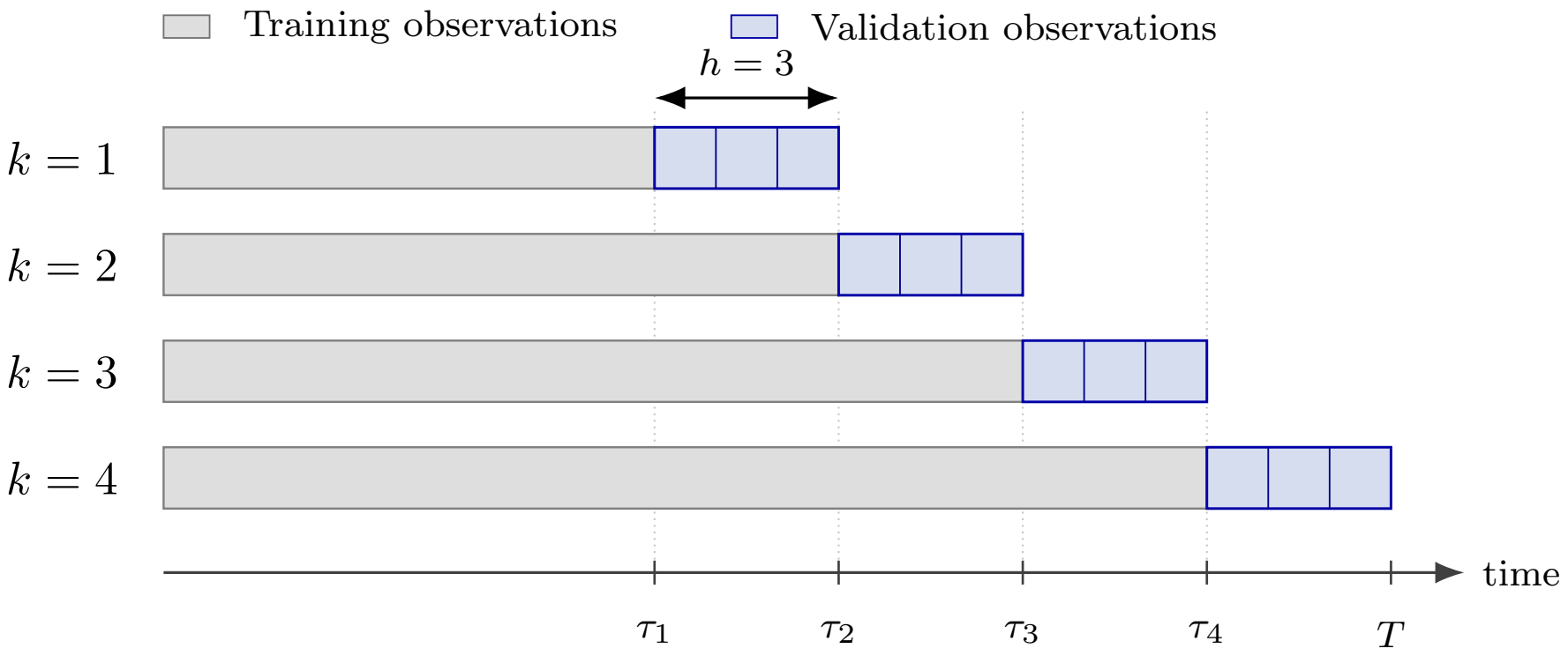
\begin{figure}[h]
\centering
\begin{tikzpicture}[x=0.46cm,y=1cm,font=\small]

  % Legend
  \filldraw[fill=black!13,draw=black!55,line width=0.35pt]
      (0,4.53) rectangle (0.75,4.70);
  \node[anchor=west,font=\scriptsize]
      at (1.0,4.615) {Training observations};

  \filldraw[fill=cyan!32!blue!14,
            draw=blue!65!black,line width=0.35pt]
      (9.25,4.53) rectangle (10,4.70);
  \node[anchor=west,font=\scriptsize]
      at (10.25,4.615) {Validation observations};

  % Validation-origin guides
  \foreach \x in {8,11,14,17} {
    \draw[densely dotted,black!22,line width=0.4pt]
      (\x,0.47) -- (\x,3.99);
  }

  % Expanding training windows and validation blocks
  \foreach \k/\endtrain/\y in
      {1/8/3.4,2/11/2.6,3/14/1.8,4/17/1.0} {

    \pgfmathsetmacro{\endval}{\endtrain+3}

    \node[anchor=east,font=\small]
        at (-0.45,{\y+0.23}) {$k=\k$};

    \filldraw[fill=black!13,draw=black!50,
              line width=0.45pt]
        (0,\y) rectangle (\endtrain,{\y+0.46});

    \filldraw[fill=cyan!32!blue!14,
              draw=blue!65!black,line width=0.55pt]
        (\endtrain,\y) rectangle (\endval,{\y+0.46});

    \foreach \j in {1,2} {
      \pgfmathsetmacro{\subx}{\endtrain+\j}
      \draw[blue!55!black,line width=0.35pt]
        (\subx,\y) -- (\subx,{\y+0.46});
    }
  }

  % Forecast horizon
  \draw[{Latex[length=2.3mm]}-{Latex[length=2.3mm]},
        line width=0.6pt]
      (8,4.08) -- (11,4.08);
  \node[above=1pt,font=\scriptsize]
      at (9.5,4.08) {$h=3$};

  % Shared time axis
  \draw[-{Latex[length=2.2mm]},
        black!75,line width=0.6pt]
      (0,0.52) -- (21.2,0.52);

  \foreach \x/\lbl in
      {8/{\tau_1},11/{\tau_2},14/{\tau_3},
       17/{\tau_4},20/{T}} {
    \draw[black!75,line width=0.5pt]
      (\x,0.43) -- (\x,0.61);
    \node[below=4pt,font=\scriptsize]
      at (\x,0.43) {$\lbl$};
  }

  \node[right,font=\scriptsize]
      at (21.2,0.52) {time};

\end{tikzpicture}

\caption{Expanding-window validation with $K=4$ validation
origins and forecast horizon $h=3$. At origin $\tau_k$,
the model is fitted using all observations through
$\tau_k$ and evaluated on the next $h$ observations.
Training samples expand, whereas validation blocks
do not overlap.}
\label{fig:expanding_window_validation}
\end{figure}

Since AIC-based model selection does not directly target
forecasting performance, we also provide a forecast-based
order-selection procedure using expanding-window validation
within the training sample. The final $Kh$ observations of
the training sample are divided into $K$ consecutive,
non-overlapping validation blocks, each containing $h$
observations. Let $\tau_1,\ldots,\tau_K$ denote the
corresponding forecast origins, with
$\tau_{k+1}=\tau_k+h$. At each origin $\tau_k$, the model
is fitted using observations up to that origin and
evaluated on forecasts of the next $h$ observations.
Figure~\ref{fig:expanding_window_validation} illustrates
this validation scheme.

\FloatBarrier

The candidate orders are obtained from an initial stepwise
AIC search using the observations preceding the first
validation block. The three orders with the lowest AIC
among those evaluated are retained by default, supplemented
by the best non-seasonal order identified during the search
and the benchmark orders $(1,1,0,0)$ and $(0,0,0,0)$,
both retaining tempered fractional differencing, subject
to the specified order bounds. Each candidate is refitted at every validation origin using only the observations available up to that origin. Only candidate orders that can be successfully fitted at every validation origin are considered.

Let $F_{\mathbf{o},k,r}$ denote the Gaussian predictive
cumulative distribution function (CDF) for
$y_{\tau_k+r}$ under candidate order $\mathbf{o}$,
based on observations available up to origin $\tau_k$,
with its mean and variance computed using
\eqref{eq:forecast_mean} and
\eqref{eq:forecast_covariance}. Candidates are evaluated using the mean continuous ranked
probability score (CRPS; \citealp{GneitingT2007StrictlyProper}),
\begin{align}
    \overline C(\mathbf{o})
    &=\frac{1}{K}\sum_{k=1}^K C_k(\mathbf{o}),
    &C_k(\mathbf{o})
    &=\frac{1}{h}\sum_{r=1}^h
       \operatorname{CRPS}\bigl(F_{\mathbf{o},k,r},
                                  y_{\tau_k+r}\bigr).
    \label{eq:artfimax_cv_crps}
\end{align}
The minimum-score rule selects the candidate order with
the smallest $\overline C(\mathbf{o})$. Alternatively,
for $K\geq2$, we provide a one-standard-error (one-SE)
rule that favours more parsimonious models. Let
$\mathbf{o}_{\min}=\arg\min_{\mathbf{o}}\overline C(\mathbf{o})$
and define
\begin{align}
    \widehat{\operatorname{se}}_{\min}
    &=\left\{\frac{1}{K(K-1)}
      \sum_{k=1}^K
      \bigl[C_k(\mathbf{o}_{\min})
            -\overline C(\mathbf{o}_{\min})\bigr]^2
      \right\}^{1/2}.
    \label{eq:artfimax_cv_se}
\end{align}
Among candidates satisfying
$\overline C(\mathbf{o})\leq
\overline C(\mathbf{o}_{\min})+
\widehat{\operatorname{se}}_{\min}$, we select the one with
the fewest regular and seasonal AR and MA coefficients,
measured by $p+q+P+Q$; ties in this sum are resolved
in favour of the model with the smaller mean CRPS. Finally, the selected order is refitted on the full
training sample before forecasting. The application of the one-SE rule is illustrated using
real data in Section~\ref{subsec:application_electricity}.

\section{Applications}
\label{sec:applications}

\subsection{Forecast evaluation}
\label{subsec:application_evaluation}

Following model-order selection and parameter estimation
described in Section~\ref{sec:estimation}, we evaluate
forecasting performance using rolling-origin train-test
splits. As in Figure~\ref{fig:expanding_window_validation},
successive forecast origins are separated by $h$
observations, resulting in non-overlapping test blocks
of length $h$. However, unlike the expanding-window
validation used for model-order selection, here the training
windows have a fixed length and move forward by $h$
observations at each origin.

We assess point forecasting accuracy using the root mean
squared scaled error (RMSSE), which builds on the scaled
forecast errors in \cite{HyndmanRJ2006AnotherLook}
and is adopted in the M5 competition
\citep{MakridakisS2022M5Accuracy}. For series $i$ and forecast origin $T$, let $a_{i,T}$
denote the index of the first nonzero observation in
the training window for the M5 application in
Section~\ref{subsec:application_m5}, and the first training
observation for the electricity application in
Section~\ref{subsec:application_electricity}. Define
\begin{align}
    S_{i,T}^{2}
    &=\frac{1}{T-a_{i,T}}
      \sum_{t=a_{i,T}+1}^{T}(y_{i,t}-y_{i,t-1})^{2},\\
    \operatorname{RMSSE}_{i,T}
    &=\left\{\frac{1}{h S_{i,T}^{2}}
       \sum_{r=1}^{h}
       (y_{i,T+r}-\widehat{\mu}_{i,T,h}^{(r)})^{2}
       \right\}^{1/2},
    \label{eq:app_rmsse}
\end{align}
where $\widehat{\mu}_{i,T,h}^{(r)}$ is the fitted
predictive mean for series $i$ at horizon $r$,
obtained from \eqref{eq:forecast_mean}. The scaling
factor is calculated using the training observations only.

We evaluate probabilistic forecasts using the continuous
ranked probability score
\begin{align}
    \operatorname{CRPS}(F,y)
    &=\int_{-\infty}^{\infty}
       \bigl\{F(z)-\mathbb{I}(y\leq z)\bigr\}^{2}\,dz,
    \label{eq:app_crps}
\end{align}
where $F$ denotes the predictive cumulative distribution
function. RMSSE is averaged over evaluation origins,
whereas CRPS is averaged over forecast horizons and
evaluation origins. Lower values of RMSSE and CRPS
indicate better forecasting performance. Since CRPS is expressed
in the units of the response, the M5 results are reported
separately by aggregation level. We also assess the
empirical coverage of nominal 95\% prediction intervals.

\subsection{Application 1: Aggregated M5 retail sales}
\label{subsec:application_m5}

The M5 Forecasting Competition data contain daily unit sales for
30,490 item--store series from Walmart stores in three US states
\citep{MakridakisS2022M5Competition}. We consider the 154 aggregate
series at aggregation levels 1--9, ranging from total sales to
store--department totals; see Table~\ref{tab:supp_m5_levels} in Section~\ref{subsec:supp_m5} for details. Although hierarchical forecast reconciliation
can be used to ensure consistency across aggregation levels
\citep{Hyndman2011Hierarchical}, we forecast each aggregated series
separately without imposing reconciliation constraints. We exclude
the more disaggregated levels 10--12 because their substantial
number of zero sales observations makes a Gaussian forecasting
model less suitable.

For ARTFIMA-X models, we construct the exogenous predictors
from calendar information. Table~\ref{tab:m5_calendar_predictors}
summarises the predictor groups. These capture weekly, annual and
within-month patterns, holidays and special events, and the timing
of Supplemental Nutrition Assistance Program (SNAP) purchase days.
The SNAP variables are included separately for each state represented
in an aggregate. All predictor values are known over the forecast horizon from the calendar.

\begin{table}[h]
\centering
\small
\caption{Calendar predictors used in the M5 application.
The number of variables (\# Var) is reported before removing constant
or linearly dependent predictors. SNAP denotes the Supplemental
Nutrition Assistance Program, and $J$ is the number of states
represented in each aggregated series. Thus, $J=3$ for
aggregates spanning all three states and $J=1$ for
state- or store-specific aggregates.}
\label{tab:m5_calendar_predictors}
\begin{tabular}{p{0.25\linewidth}p{0.59\linewidth}r}
\toprule
Predictor group & Description & \# Var \\
\midrule
Weekdays & Six weekday indicators, with one reference day & 6 \\
Trend & Linear time index & 1 \\
Annual cycles & Two sine--cosine pairs with period 365.25 days & 4 \\
Within-month cycles & Three sine--cosine pairs based on the day of the month & 6 \\
Month boundaries & Indicators for the first and last three days of each month & 2 \\
Event types & Cultural, national, religious and sporting events, including neighbouring days & 12 \\
Named holidays & Indicators for nine named holidays & 9 \\
Holiday windows & Lead and lag indicators around three holiday groups & 6 \\
State SNAP & SNAP timing indicators and weekday interactions for each state & $10J$ \\
Weekend interactions & Weekend indicator interacted with the first within-month sine--cosine pair & 2 \\
\midrule
Total & & $48+10J$ \\
\bottomrule
\end{tabular}
\end{table}
\FloatBarrier

We consider three comparisons: AutoARTFIMA against AutoARIMA
as a benchmark between automatic forecasting methods allowing
regular and seasonal dynamics but different differencing
specifications; AutoARTFIMA-X against AutoARTFIMA to assess
the contribution of exogenous predictors, with both models
using the same order-selection procedure but potentially
selecting different orders; and fixed-order ARTFIMA-X against
ARIMA-X to assess the differencing specification. The last comparison uses the same calendar predictors and orders
$(p,q,P,Q)=(1,1,0,0)$ in both models. This choice of a parsimonious
specification without seasonal AR and MA components is motivated
by the fact that the calendar predictors already account for
systematic seasonal variation. In ARIMA-X, predictors enter
the dynamic equation as in ARTFIMA-X, but the tempered fractional
operator is replaced by $(1-B)^{d_I}$, with $d_I\in\{0,1,2\}$
selected using a KPSS-based procedure \citep{Kwiatkowski1992KPSS}. Across the 154 series and 13 evaluation periods,
the KPSS-based procedure selects $d_I=0$ in 6.44\%
of the cases and $d_I=1$ in 93.56\% of the cases,
with $d_I=2$ never selected. All ARTFIMA-family models and ARIMA-X are estimated using conditional Gaussian maximum likelihood, as described in
Section~\ref{subsec:conditional_mle}. We use a rolling
training window of 1,095 days to forecast the next 28 days,
with 13 non-overlapping evaluation periods. Seasonal
components, when included, use a weekly period of $s=7$
days. For automatic order selection, we use the AIC-based
search with maximum orders $p=q=2$ and $P=Q=1$,
with at most 30 candidate evaluations.

\begin{figure}[h]
\centering
\includegraphics[width=\linewidth]{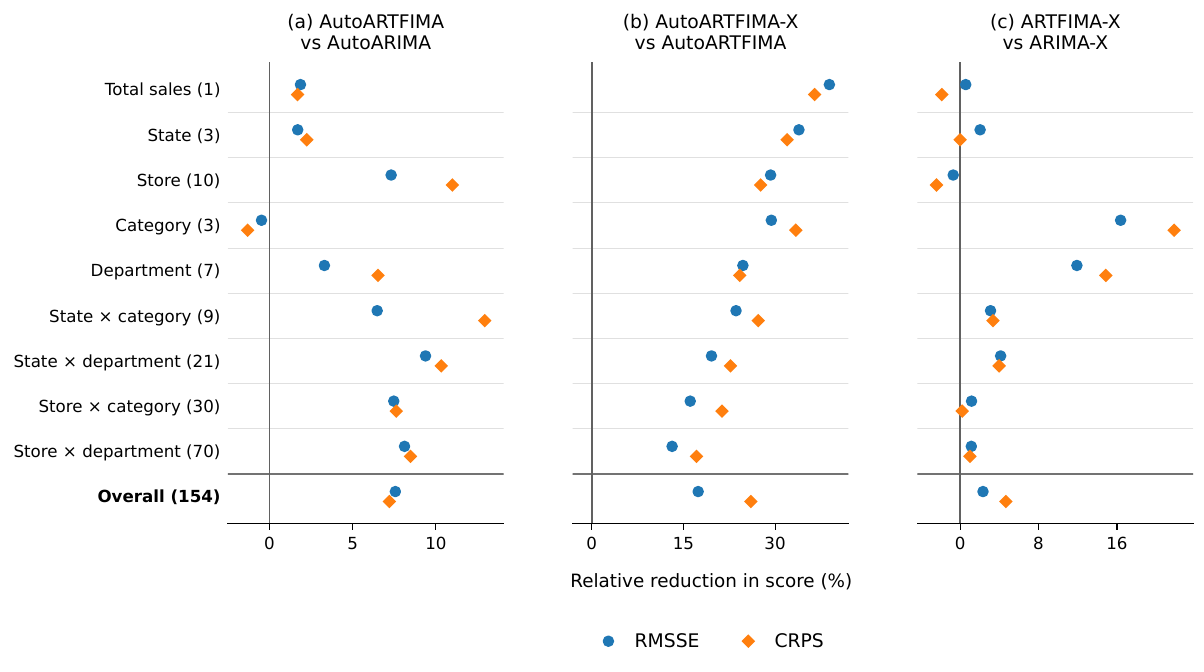}
\caption{Relative reductions in RMSSE (circles) and CRPS
(diamonds) for the M5 aggregation levels.
(a) Comparison of automatic forecasting methods without
exogenous predictors.
(b) Effect of incorporating calendar predictors.
(c) Comparison of tempered fractional and integer
differencing with identical predictors and fixed AR and
MA orders. For each comparison $A$ vs $B$, the percentage
reduction is calculated relative to $B$, so positive
values favour $A$. The automatic methods select regular
and seasonal orders separately for each series and
forecast origin, whereas the fixed-order comparison uses
$(p,q,P,Q)=(1,1,0,0)$ for both models. Scores are averaged
over 13 forecast origins and the series at each
aggregation level; the overall averages weight all
154 series equally. Numbers in parentheses indicate
the number of series at each level.}
\label{fig:m5_relative_improvements}
\end{figure}

Figure~\ref{fig:m5_relative_improvements} presents the
percentage reductions in RMSSE and CRPS for the three
comparisons. 

%\FloatBarrier

In Figure~\ref{fig:m5_relative_improvements}(a),
AutoARTFIMA improves on AutoARIMA at eight of the
nine aggregation levels, reducing overall RMSSE and
CRPS by 7.56\% and 7.20\%, respectively.
Panel (b) demonstrates the benefits of incorporating
calendar predictors, with improvements at every
aggregation level and overall reductions of 17.42\%
in RMSSE and 26.03\% in CRPS. These improvements
reflect both the inclusion of predictors and any
resulting changes in the selected orders.
Panel (c) shows that, with identical predictors and
fixed AR and MA orders, tempered fractional
differencing improves overall forecasting performance
relative to integer differencing, with reductions of
2.33\% in RMSSE and 4.67\% in CRPS.

Finally, we examine the empirical coverage of the nominal
95\% prediction intervals. AutoARIMA and AutoARTFIMA
achieve coverage of 93.99\% and 93.61\%, respectively,
while AutoARTFIMA-X achieves 89.75\%.
For the fixed-order models, coverage is 90.70\% for
ARIMA-X and 89.71\% for ARTFIMA-X. Thus, although
incorporating exogenous predictors improves forecasting
performance in terms of RMSSE and CRPS, it reduces
empirical coverage, possibly because the estimated
predictive variance decreases proportionally more than
the actual forecast error variance.

\subsection{Application 2: Victorian electricity demand}
\label{subsec:application_electricity}

The Victorian electricity demand data contain half-hourly
observations from Victoria, Australia, supplied with the
\texttt{stR} package \citep{DokumentovA2025stRVignette}.
The data cover 115 consecutive days (5,520 observations),
starting on 10 January 2000, together with a workday
classification that accounts for weekends and holidays.
Unlike the daily M5 retail sales data, electricity demand
is observed at half-hourly intervals, allowing us to
investigate intraday forecasting patterns.

We construct 32 exogenous predictors from calendar information
and a linear trend, as summarised in
Table~\ref{tab:electricity_predictors}. Daily and weekly
sine--cosine terms capture periodic variation, while a
non-workday indicator and its interactions with the daily
sine--cosine terms allow the within-day pattern to differ
between workdays and non-workdays. All predictor values are known over the forecast horizon.

\begin{table}[h]
\centering
\small
\caption{Exogenous predictors used in the Victorian electricity
application. The number of variables (\# Var) is reported before
removing constant or linearly dependent predictors.}
\label{tab:electricity_predictors}
\begin{tabular}{p{0.29\linewidth}p{0.55\linewidth}r}
\toprule
Predictor group & Description & \# Var \\
\midrule
Daily cycles & Six sine--cosine pairs with period 48 half-hours & 12 \\
Weekly cycles & Three sine--cosine pairs with period 336 half-hours & 6 \\
Non-workday & Indicator for weekends and holidays & 1 \\
Daily interactions & Non-workday indicator interacted with the 12 daily sine--cosine terms & 12 \\
Trend & Linear time index & 1 \\
\midrule
Total & & 32 \\
\bottomrule
\end{tabular}
\end{table}

We consider seven forecasting methods: four fixed-order
models (ARMA-X, ARTFIMA-X, ARMA-X (DLR) and ARTFIMA-X
(DLR); see \citealp{goodwin2026dynamic} for the latter) and three automatic methods (AutoARTFIMA-X with
AIC-based or forecast-based order selection, and
AutoARIMA-X (DLR)). The fixed-order models allow us to assess the contribution of tempered fractional dynamics and the effect of incorporating exogenous predictors in different ways.
Recall that in our formulation, exogenous predictors
enter the dynamic equation, whereas in the DLR
formulation they enter the regression mean, with the
regression errors following a time-series process
\citep{pankratz2012forecasting}. The automatic
methods allow us to assess the benefits of forecast-based
order selection and benchmark our proposed procedure
against AutoARIMA-X (DLR) as implemented in the
\texttt{StatsForecast} package \citep{garza2022statsforecast}.
For AutoARIMA-X (DLR), seasonal differencing is fixed
at zero for consistency with our model specification.
As in the M5 application, we use orders
$(p,q,P,Q)=(1,1,0,0)$ for the fixed-order models.
All models use the same set of exogenous predictors.
The fixed-order models and AutoARTFIMA-X are estimated
using conditional Gaussian maximum likelihood, as described
in Section~\ref{subsec:conditional_mle}. We use a rolling
training window of 28 days (1,344 observations) to forecast
the next day (48 half-hours), with 16 non-overlapping
evaluation periods. Seasonal components, when included,
use a daily period of $s=48$ half-hours. The AIC search
uses the same maximum orders and candidate evaluation
budget as in the M5 application. Forecast-based selection
uses seven one-day validation blocks and the one-SE rule
from Section~\ref{subsec:automatic_selection}.

Table~\ref{tab:electricity_results} reports mean RMSSE, CRPS
and empirical coverage of the nominal 95\% prediction
intervals for all seven forecasting methods. The table shows that incorporating
tempered fractional dynamics improves both RMSSE and CRPS,
irrespective of how the exogenous predictors enter the model.
Further improvements are obtained by incorporating the
predictors in the dynamic equation rather than in the
regression mean. Among the automatic methods, forecast-based
order selection substantially improves forecasting performance
relative to AIC-based selection and also outperforms
the benchmark AutoARIMA-X (DLR) implemented in
\texttt{StatsForecast}. However, undercoverage of the nominal 95\% prediction
intervals is generally more pronounced than in the M5
application. Coverage is similar across the fixed-order
models, while AutoARTFIMA-X (AIC) achieves the highest
coverage among all methods considered. Thus, although
forecast-based order selection improves both RMSSE and
CRPS relative to AIC-based selection, it results in
lower empirical coverage.

\begin{table}[h]
\centering
\small
\caption{Mean RMSSE, CRPS and empirical coverage of nominal
95\% prediction intervals over 16 forecast days in the
Victorian electricity application. The fixed-order models use
$(p,q,P,Q)=(1,1,0,0)$. All models use the same 32 predictors.
ARMA-X and ARTFIMA-X use predictors in the dynamic equation;
DLR denotes regression with dependent errors. Lower RMSSE
and CRPS values are better, with the best values within
each group of methods highlighted in bold.}
\label{tab:electricity_results}
\begin{tabular}{lrrr}
\toprule
Model & RMSSE & CRPS & Coverage (\%) \\
\midrule
\multicolumn{4}{l}{\textit{Fixed-order models}} \\
ARMA-X ($d=0$) & 1.34 & 107.40 & 78.26 \\
ARTFIMA-X & \textbf{1.21} & \textbf{94.97} & 77.99 \\
ARMA-X (DLR) ($d=0$) & 1.39 & 111.87 & 78.26 \\
ARTFIMA-X (DLR) & 1.27 & 99.39 & 79.56 \\
\midrule
\multicolumn{4}{l}{\textit{Automatic forecasting methods}} \\
AutoARIMA-X (DLR) & 1.25 & 98.22 & 87.76 \\
AutoARTFIMA-X (AIC) & 1.49 & 111.13 & 90.10 \\
AutoARTFIMA-X (one-SE) & \textbf{1.22} & \textbf{95.96} & 79.43 \\
\bottomrule
\end{tabular}
\end{table}

\begin{figure}[h]
\centering
\begin{tikzpicture}[x=0.30cm,y=0.75cm,font=\small,declare function={scorex(\x)=(\x-70)*3/7;}]

    \def\mincrps{81.16}
    \def\crpscutoff{101.34}

    % Region satisfying the one-SE criterion
    \fill[blue!7] (0,-0.5) rectangle ({scorex(\crpscutoff)},5.5);

    % Vertical grid lines and horizontal axis labels
    \foreach \v in {70,80,...,140} {
        \draw[black!10]
            ({scorex(\v)},-0.5) -- ({scorex(\v)},5.5);
        \draw ({scorex(\v)},-0.5) -- ({scorex(\v)},-0.6);
        \node[below] at ({scorex(\v)},-0.6) {\v};
    }

    % Horizontal guides
    \foreach \y in {0,...,5} {
        \draw[black!10] (0,\y) -- (30,\y);
    }

    % Minimum CRPS
    \draw[densely dotted,black,thick]
        ({scorex(\mincrps)},-0.5) -- ({scorex(\mincrps)},5.5);

    % One-SE threshold
    \draw[dashed,blue!70!black,thick]
        ({scorex(\crpscutoff)},-0.5) -- ({scorex(\crpscutoff)},5.5);

    % Candidate models
    \foreach \ord/\score/\y/\chosen in {
        {(0,0,0,0)}/107.38/5/0,
        {(1,1,0,0)}/101.87/4/0,
        {(2,2,0,0)}/98.04/3/1,
        {(1,1,1,1)}/135.73/2/0,
        {(2,1,1,1)}/81.16/1/0,
        {(2,2,1,1)}/126.34/0/0
    } {
        \ifnum\chosen=1\relax
            \tikzset{rowlabel/.style={text=blue!70!black,font=\small\bfseries\boldmath}}
            \fill[blue!70!black] ({scorex(\score)},\y) circle[radius=3pt];
        \else
            \tikzset{rowlabel/.style={}}
            \fill[black!65] ({scorex(\score)},\y) circle[radius=2pt];
        \fi
        \node[anchor=east,rowlabel] at (-0.8,\y) {$\ord$};
        \node[anchor=west,rowlabel] at (31,\y) {\score};
    }

    % Column headings
    \node[anchor=east] at (-0.8,6) {$(p,q,P,Q)$};
    \node[anchor=west] at (31,6) {CRPS};

    % Legend above the plotting area
    \draw[densely dotted,black,thick]
        (3,6.9) -- (5,6.9);
    \node[anchor=west] at (5.5,6.9)
        {Minimum CRPS};

    \draw[dashed,blue!70!black,thick]
        (17,6.9) -- (19,6.9);
    \node[anchor=west] at (19.5,6.9)
        {One-SE threshold};

    % Horizontal axis
    \draw[black] (0,-0.5) -- (30,-0.5);
    \node[below] at (15,-1.25)
        {Mean validation CRPS};

    % Legend below the plotting area
    \fill[blue!70!black] (6,-2.4)
        circle[radius=3pt];
    \node[anchor=west] at (6.7,-2.4)
        {Model selected by the one-SE rule};

\end{tikzpicture}
\caption{Illustration of forecast-based model-order selection
described in Section~\ref{subsec:automatic_selection}
using the one-SE rule for the fifth evaluation day (21 April 2000)
in the Victorian electricity application.
Each candidate order is evaluated using seven one-day
validation blocks. The dotted line indicates the minimum
mean validation CRPS, while the dashed line indicates
the one-SE threshold. The shaded region indicates the
range of CRPS values satisfying the one-SE criterion.
The minimum mean validation CRPS is 81.16 for $(2,1,1,1)$.
The selected order, $(2,2,0,0)$, scores 98.04, within the
one-SE threshold of 101.34.}
\label{fig:electricity_order_selection}
\end{figure}
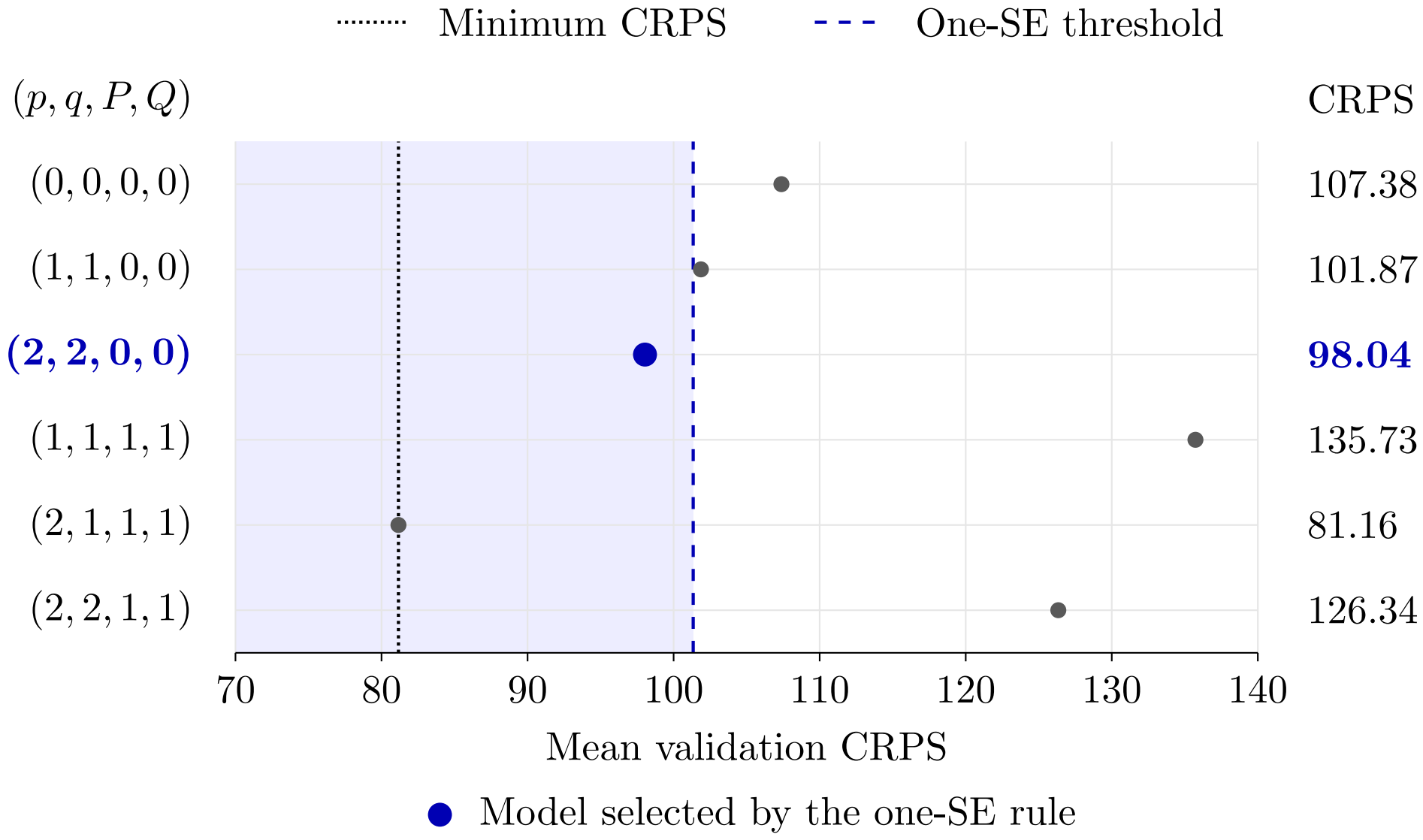

To illustrate the forecast-based order-selection
procedure, Figure~\ref{fig:electricity_order_selection}
shows the mean validation CRPS for the six candidate
orders shortlisted following the initial AIC search
(see Section~\ref{subsec:automatic_selection} for details). Although $(2,1,1,1)$ achieves the lowest mean CRPS,
the one-SE rule selects the more parsimonious order $(2,2,0,0)$. This illustrates how the procedure
favours parsimony while limiting the increase in
mean validation CRPS to within one standard error
of the minimum. Across the remaining 15 evaluation days, the rule
selects the simplest candidate, $(0,0,0,0)$, which
retains tempered fractional differencing but no regular
or seasonal AR and MA components. This highlights the
ability of tempered fractional dynamics to capture
serial dependence parsimoniously.

\FloatBarrier

\begin{figure}[h]
\centering
\includegraphics[width=0.85\linewidth]{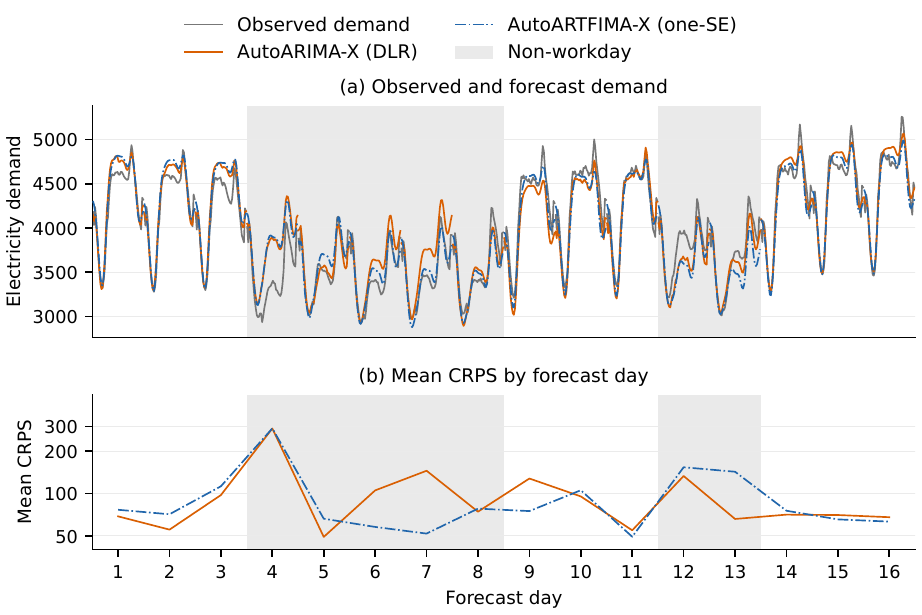}
\caption{Victorian electricity demand and forecast performance
for AutoARTFIMA-X (one-SE) and AutoARIMA-X (DLR) across 16
evaluation days. Both models use the same 32 predictors.
(a) Observed demand and forecast means, with each daily path
obtained from a separate 48-step forecast.
(b) Mean CRPS over the 48 half-hours of each evaluation day,
shown on a logarithmic vertical scale.
Shading indicates non-workdays.}
\label{fig:electricity_forecast_examples}
\end{figure}

Finally, to illustrate how forecasting performance varies
across days, Figure~\ref{fig:electricity_forecast_examples}
compares the forecasts from AutoARTFIMA-X (one-SE) and
AutoARIMA-X (DLR) over the 16 evaluation days.
Panel (a) shows that both methods capture the recurring
daily patterns on workdays and non-workdays, with
AutoARTFIMA-X tracking the observed demand more closely
on several days. Panel (b) compares the CRPS averaged
over the 48 half-hours of each day, with AutoARTFIMA-X
achieving a lower overall CRPS. To illustrate how forecasting
performance varies within the day, Figure~\ref{fig:supp_electricity_intraday_crps} in Section~\ref{subsec:supp_electricity}
of the supplementary material compares the CRPS for each
half-hour averaged over the 16 evaluation days.

\FloatBarrier

\section{Conclusion and future research}
\label{sec:conclusions}

We develop a seasonal ARTFIMA-X framework for probabilistic
forecasting with exogenous predictors and tempered fractional
dynamics. Exogenous predictors enter the dynamic equation,
allowing their effects to propagate over time. We estimate
the model using conditional Gaussian maximum likelihood,
with regression coefficients and innovation variance profiled
out, and consider both AIC-based and forecast-based model-order
selection. The framework provides a joint Gaussian predictive
distribution over the forecast horizon and is illustrated
using retail sales and electricity demand data.

The empirical results demonstrate the benefits of tempered
fractional dynamics for both point and probabilistic
forecasting. The M5 application highlights the additional
gains from incorporating calendar predictors, while the
electricity application illustrates the advantages of
allowing predictor effects to propagate through the dynamic
model, in contrast to the corresponding dynamic linear
regression formulation. The second application also highlights the benefits
of targeting forecasting performance directly in
automatic model-order selection rather than relying
solely on an in-sample criterion such as AIC, although
AIC-based selection achieves the highest empirical
coverage among all methods considered. Despite these
improvements, empirical coverage of the 95\% prediction
intervals remains below the nominal level in both
applications, with more pronounced undercoverage for
most models in the electricity application.

Several directions for future research emerge from this
work. First, the undercoverage observed in our empirical
applications may partly be explained by our use of
plug-in parameter estimates. A Bayesian treatment would
account for parameter uncertainty and could potentially improve
predictive calibration. Second, while future values of
the exogenous predictors are known in our applications,
the framework could be extended to settings where
predictors must themselves be forecast. Third, an alternative
to time-domain estimation is to use the Whittle likelihood
\citep{whittle1953estimation}, as considered by
\citet{goodwin2026dynamic} for dynamic linear regression
models with ARTFIMA errors. Adapting this approach to our
ARTFIMA-X specification would enable the use of spectral
subsampling \citep{salomone2020spectral}; see also
\citet{villani2024spectral} for multivariate ARTFIMA models.
This could accelerate inference for ultra-long time series,
providing an alternative to the time-domain subsampling
approach discussed in Section~\ref{subsec:conditional_mle}.
An additional advantage of working in the frequency domain
is the possibility of parallelising Bayesian inference across
frequencies using the spectral divide-and-conquer approach
in \citet{wang2026spectral}.

\section*{Acknowledgements}

The authors thank Thomas Goodwin and Mark Youssef for their contributions during the early stages of this project. Feng Li was supported by National Natural Science Foundation of China (Nos. 72671008 and 72495123) and the ``Fundamental Research Funds for the Central Universities, Peking University''.

\bibliographystyle{apalike}
\bibliography{ref_ARTFIMAX}

\begin{thebibliography}{}

\bibitem[Akaike, 1974]{akaike1974new}
Akaike, H. (1974).
\newblock A new look at the statistical model identification.
\newblock {\em IEEE Transactions on Automatic Control}, 19(6):716--723.

\bibitem[Box et~al., 2015]{box2015time}
Box, G.~E., Jenkins, G.~M., Reinsel, G.~C., and Ljung, G.~M. (2015).
\newblock {\em Time Series Analysis: Forecasting and Control}.
\newblock John Wiley \& Sons.

\bibitem[Bradbury et~al., 2018]{bradbury2018jax}
Bradbury, J., Frostig, R., Hawkins, P., Johnson, M.~J., Katariya, Y., Leary,
  C., Maclaurin, D., Necula, G., Paszke, A., Vander{P}las, J.,
  Wanderman-{M}ilne, S., and Zhang, Q. (2018).
\newblock {JAX}: {C}omposable transformations of {P}ython+{N}um{P}y programs.

\bibitem[Byrd et~al., 1995]{byrd1995limited}
Byrd, R.~H., Lu, P., Nocedal, J., and Zhu, C. (1995).
\newblock A limited memory algorithm for bound constrained optimization.
\newblock {\em SIAM Journal on Scientific Computing}, 16(5):1190--1208.

\bibitem[Charfeddine et~al., 2023]{charfeddine2023modeling}
Charfeddine, L., Zaidan, E., Alban, A.~Q., Bennasr, H., and Abulibdeh, A.
  (2023).
\newblock Modeling and forecasting electricity consumption amid the {COVID-19}
  pandemic: {M}achine learning vs. nonlinear econometric time series models.
\newblock {\em Sustainable Cities and Society}, 98:104860.

\bibitem[Cooley and Tukey, 1965]{cooley1965algorithm}
Cooley, J.~W. and Tukey, J.~W. (1965).
\newblock {An algorithm for the machine calculation of complex Fourier series}.
\newblock {\em Mathematics of Computation}, 19(90):297--301.

\bibitem[Dokumentov, 2025]{DokumentovA2025stRVignette}
Dokumentov, A. (2025).
\newblock Package {stR}.
\newblock \url{https://pkg.robjhyndman.com/stR/articles/stRvignette.html}.
\newblock Package vignette, 3 September 2025.

\bibitem[Garza et~al., 2022]{garza2022statsforecast}
Garza, A., {Mergenthaler Canseco}, M., Chall{\'u}, C., and Olivares, K.~G.
  (2022).
\newblock {StatsForecast}: {L}ightning fast forecasting with statistical and
  econometric models.

\bibitem[Gneiting and Raftery, 2007]{GneitingT2007StrictlyProper}
Gneiting, T. and Raftery, A.~E. (2007).
\newblock Strictly proper scoring rules, prediction, and estimation.
\newblock {\em Journal of the American Statistical Association},
  102(477):359--378.

\bibitem[Goodwin et~al., 2026]{goodwin2026dynamic}
Goodwin, T., Quiroz, M., and Kohn, R. (2026).
\newblock Dynamic linear regression models for forecasting time series with
  semi long memory errors.
\newblock {\em arXiv preprint arXiv:2408.09096v3}.

\bibitem[Granger and Joyeux, 1980]{granger1980introduction}
Granger, C.~W. and Joyeux, R. (1980).
\newblock An introduction to long-memory time series models and fractional
  differencing.
\newblock {\em Journal of Time Series Analysis}, 1(1):15--29.

\bibitem[Hosking, 1981]{hosking1981frac}
Hosking, J.~R. (1981).
\newblock Fractional differencing.
\newblock {\em Biometrika}, 68(1):165--176.

\bibitem[Hyndman et~al., 2011]{Hyndman2011Hierarchical}
Hyndman, R.~J., Ahmed, R.~A., Athanasopoulos, G., and Shang, H.~L. (2011).
\newblock Optimal combination forecasts for hierarchical time series.
\newblock {\em Computational Statistics \& Data Analysis}, 55(9):2579--2589.

\bibitem[Hyndman and Athanasopoulos, 2021]{HyndmanRJ2021ForecastingPrinciples}
Hyndman, R.~J. and Athanasopoulos, G. (2021).
\newblock {\em Forecasting: Principles and Practice}.
\newblock OTexts, 3rd edition.

\bibitem[Hyndman and Khandakar, 2008]{HyndmanRJ2008AutomaticTime}
Hyndman, R.~J. and Khandakar, Y. (2008).
\newblock Automatic time series forecasting: The forecast package for {R}.
\newblock {\em Journal of Statistical Software}, 27(3):1--22.

\bibitem[Hyndman and Koehler, 2006]{HyndmanRJ2006AnotherLook}
Hyndman, R.~J. and Koehler, A.~B. (2006).
\newblock Another look at measures of forecast accuracy.
\newblock {\em International Journal of Forecasting}, 22(4):679--688.

\bibitem[Kwiatkowski et~al., 1992]{Kwiatkowski1992KPSS}
Kwiatkowski, D., Phillips, P. C.~B., Schmidt, P., and Shin, Y. (1992).
\newblock Testing the null hypothesis of stationarity against the alternative
  of a unit root: {H}ow sure are we that economic time series have a unit root?
\newblock {\em Journal of Econometrics}, 54(1--3):159--178.

\bibitem[Makridakis et~al., 2022a]{MakridakisS2022M5Accuracy}
Makridakis, S., Spiliotis, E., and Assimakopoulos, V. (2022a).
\newblock {M5} accuracy competition: Results, findings, and conclusions.
\newblock {\em International Journal of Forecasting}, 38(4):1346--1364.

\bibitem[Makridakis et~al., 2022b]{MakridakisS2022M5Competition}
Makridakis, S., Spiliotis, E., and Assimakopoulos, V. (2022b).
\newblock The {M5} competition: Background, organization and implementation.
\newblock {\em International Journal of Forecasting}, 38(4):1325--1336.

\bibitem[Meerschaert et~al., 2014]{Meerschaert2014tempered}
Meerschaert, M.~M., Sabzikar, F., Phanikumar, M.~S., and Zeleke, A. (2014).
\newblock Tempered fractional time series model for turbulence in geophysical
  flows.
\newblock {\em Journal of Statistical Mechanics: Theory and Experiment},
  2014(9):P09023.

\bibitem[Pankratz, 2012]{pankratz2012forecasting}
Pankratz, A. (2012).
\newblock {\em {Forecasting with Dynamic Regression Models}}.
\newblock John Wiley \& Sons.

\bibitem[Quiroz et~al., 2026]{quiroz2026stabilised}
Quiroz, M., Bhaskaran, A., Wang, Z., and Goodwin, T. (2026).
\newblock Stabilised weighted data subsampling for accelerated {Bayesian}
  inference in models with recursive likelihoods.
\newblock {\em arXiv preprint arXiv:2605.13397v3}.

\bibitem[Robbins and Monro, 1951]{robbins1951stochastic}
Robbins, H. and Monro, S. (1951).
\newblock A stochastic approximation method.
\newblock {\em The Annals of Mathematical Statistics}, 22(3):400--407.

\bibitem[Sabzikar et~al., 2019]{sabzikar2019parameter}
Sabzikar, F., McLeod, A.~I., and Meerschaert, M.~M. (2019).
\newblock Parameter estimation for {ARTFIMA} time series.
\newblock {\em Journal of Statistical Planning and Inference}, 200:129--145.

\bibitem[Salomone et~al., 2020]{salomone2020spectral}
Salomone, R., Quiroz, M., Kohn, R., Villani, M., and Tran, M.-N. (2020).
\newblock Spectral subsampling {MCMC} for stationary time series.
\newblock In {\em International Conference on Machine Learning}, pages
  8449--8458. PMLR.

\bibitem[Villani et~al., 2024]{villani2024spectral}
Villani, M., Quiroz, M., Kohn, R., and Salomone, R. (2024).
\newblock Spectral subsampling {MCMC} for stationary multivariate time series
  with applications to vector {ARTFIMA} processes.
\newblock {\em Econometrics and Statistics}, 32:98--121.

\bibitem[Wang et~al., 2026]{wang2026spectral}
Wang, Z., Quiroz, M., Li, F., Villani, M., and Kohn, R. (2026).
\newblock Spectral divide-and-conquer {MCMC} for long stationary time series.
\newblock {\em arXiv preprint arXiv:2609.23985v2}.

\bibitem[Whittle, 1953]{whittle1953estimation}
Whittle, P. (1953).
\newblock Estimation and information in stationary time series.
\newblock {\em Arkiv f{\"o}r Matematik}, 2(5):423--434.

\end{thebibliography}

\clearpage

% For sections: prefix with S
\renewcommand{\thesection}{S\arabic{section}}

% For subsections (optional, remove if not needed)
\renewcommand{\thesubsection}{\thesection.\arabic{subsection}}

% For equations: prefix with S<section>.<equation>
\renewcommand{\theequation}{S\arabic{section}.\arabic{equation}}

% For figures and tables and lemmas
\setcounter{section}{0}
\setcounter{equation}{0}
\setcounter{lemma}{0}
\setcounter{remark}{0}
\setcounter{proposition}{0}
\setcounter{figure}{0}
\setcounter{table}{0}
\setcounter{example}{0}
\setcounter{algorithm}{0}

\renewcommand{\thefigure}{S\arabic{figure}}
\renewcommand{\thetable}{S\arabic{table}}
\renewcommand{\thelemma}{S\arabic{lemma}}
\renewcommand{\theremark}{S\arabic{remark}}
\renewcommand{\theproposition}{S\arabic{proposition}}
\renewcommand{\theexample}{S\arabic{example}}
\renewcommand{\thealgorithm}{S\arabic{algorithm}}

\setcounter{page}{1}
\renewcommand{\thepage}{S\arabic{page}}

\section{Derivation and illustration of the multi-step
predictive distribution}
\label{sec:supp_forecasting}

We provide the detailed derivation of the joint Gaussian
predictive distribution for the seasonal ARTFIMA-X model,
followed by an illustrative example with forecast horizon $h=3$.
As in the main paper, the model parameters are treated as fixed,
and the future predictor path is assumed known.

The combined dynamic filters are
\begin{align*}
    \Pi(B)&=\phi_p(B)\Phi_P(B^s)\Delta^{d,\lambda}(B),
    &\Psi(B)&=\psi_q(B)\Theta_Q(B^s).
\end{align*}
To construct the coefficients of $\Pi(B)$, write
\begin{align*}
    \phi_p(B)\Phi_P(B^s)
    &=\sum_{\ell=0}^{p+sP}a_\ell B^\ell,
    &
    \Delta^{d,\lambda}(B)
    &=\sum_{j=0}^\infty\delta_jB^j,
\end{align*}
where
$\delta_j=(-1)^j\binom{d}{j}e^{-\lambda j}$.
Multiplying these expansions and collecting powers
of $B$ gives
\begin{align}
    \pi_j
    &=\sum_{\ell=0}^{\min(j,p+sP)}
       a_\ell\delta_{j-\ell},
    \qquad j=0,1,\ldots,
    \label{eq:pi_coefficients}
\end{align}
with $\pi_0=1$. Similarly, multiplying the regular
and seasonal moving-average polynomials gives
$\Psi(B)=\sum_{j=0}^{q+sQ}\xi_jB^j$, with $\xi_0=1$.
The model therefore has the representation
\begin{align}\label{eq:model_supp}
    y_t
    &=\mathbf{x}_t^\top\boldsymbol{\beta}
      -\sum_{j=1}^\infty\pi_jy_{t-j}
      +\sum_{j=0}^{q+sQ}\xi_j\varepsilon_{t-j}.
\end{align}

To derive the joint predictive distribution of $Y_{T+1}, \dots,Y_{T+h}$, from
origin $T$, we distinguish three groups of quantities.
First, historical responses $y_t$ and innovations
$\varepsilon_t$, at times $t\leq T$, contribute through
the vectors $\mathbf{b}_{y,T}$ and
$\mathbf{b}_{\varepsilon,T}$, respectively. Second,
within-horizon responses $Y_{T+r}$ and innovations
$\varepsilon_{T+r}$, for $r=1,\ldots,h$, are collected in
$\mathbf{Y}_{T,h}=(Y_{T+1},\ldots,Y_{T+h})^\top$ and
$\boldsymbol{\varepsilon}_{T,h}
=(\varepsilon_{T+1},\ldots,\varepsilon_{T+h})^\top$,
respectively. Third, the known future predictors enter
through the $h\times m$ matrix $\mathbf{X}_{T,h}$,
whose $r$th row is $\mathbf{x}_{T+r}^\top$,
$r=1,\ldots,h$.

The historical contribution vectors
$\mathbf{b}_{y,T},\mathbf{b}_{\varepsilon,T}
\in\mathbb{R}^h$ have $r$th elements
\begin{align*}
    b_{y,T}^{(r)}
    &=\sum_{j=r}^\infty\pi_j y_{T+r-j},
    &b_{\varepsilon,T}^{(r)}
    &=\sum_{j=r}^{q+sQ}
       \xi_j\varepsilon_{T+r-j},
    \qquad r=1,\ldots,h,
\end{align*}
where an empty sum is understood to be zero, so that
$b_{\varepsilon,T}^{(r)}=0$ whenever $r>q+sQ$.
Since the summation indices satisfy $j\geq r$,
both vectors involve only quantities at times
$t\leq T$. The historical response contributions
can be computed directly from the observed history
and the coefficients $\pi_j$. To construct the
historical innovation contributions, we first recover
the innovations from the observed response and
predictor histories. Under the invertibility condition
$\psi_q(z)\Theta_Q(z^s)\neq0$ for $|z|\leq1$,
the innovations can be recovered recursively from
\begin{align}
    \varepsilon_t
    &=y_t-\mathbf{x}_t^\top\boldsymbol{\beta}
      +\sum_{j=1}^\infty\pi_jy_{t-j}
      -\sum_{j=1}^{q+sQ}\xi_j\varepsilon_{t-j},
    \qquad t\leq T,
    \label{eq:innovation_recovery}
\end{align}
assuming an infinite observed history and known model
parameters. The recursion follows by isolating
$\varepsilon_t$ in the model equation \eqref{eq:model_supp}, using $\xi_0=1$.
Invertibility ensures that the effect of initial
conditions decays. The recovered historical innovations
are then used to construct $\mathbf{b}_{\varepsilon,T}$.
Next, the response and innovation sums at horizon $r$
can be separated into their within-horizon and
historical contributions:
\begin{align*}
    \sum_{j=1}^\infty\pi_jy_{T+r-j}
    &=
    \sum_{j=1}^{r-1}\pi_jY_{T+r-j}
    +b_{y,T}^{(r)},\\
    \sum_{j=0}^{q+sQ}\xi_j\varepsilon_{T+r-j}
    &=
    \sum_{j=0}^{\min(r-1,q+sQ)}
       \xi_j\varepsilon_{T+r-j}
    +b_{\varepsilon,T}^{(r)}.
\end{align*}
The coefficients multiplying within-horizon responses
and innovations are collected in the $h\times h$
lower-triangular Toeplitz matrices $\mathbf{P}_h$
and $\mathbf{Q}_h$, respectively, with entries
\begin{align*}
    (\mathbf{P}_h)_{rc}&=
    \begin{cases}
        \pi_{r-c}, & r\geq c,\\
        0, & r<c,
    \end{cases}
    &
    (\mathbf{Q}_h)_{rc}&=
    \begin{cases}
        \xi_{r-c}, & 0\leq r-c\leq q+sQ,\\
        0, & \text{otherwise}.
    \end{cases}
\end{align*}
Both matrices have unit diagonals, since
$\pi_0=\xi_0=1$. Finally, the known future predictors
contribute through $\mathbf{X}_{T,h}\boldsymbol{\beta}$,
whose $r$th element is
$\mathbf{x}_{T+r}^\top\boldsymbol{\beta}$.
Combining these three contributions, the forecasting
recursion at horizon $r$ becomes
\begin{align*}
    Y_{T+r}
    +\sum_{j=1}^{r-1}\pi_jY_{T+r-j}
    &=
    \mathbf{x}_{T+r}^\top\boldsymbol{\beta}
    -b_{y,T}^{(r)}
    +b_{\varepsilon,T}^{(r)}\\
    &\quad+
    \sum_{j=0}^{\min(r-1,q+sQ)}
       \xi_j\varepsilon_{T+r-j},
\end{align*}
for $r=1,\ldots,h$. Stacking these equations gives
the forecasting system
\begin{align*}
    \mathbf{P}_h\mathbf{Y}_{T,h}
    &=\mathbf{X}_{T,h}\boldsymbol{\beta}
      -\mathbf{b}_{y,T}
      +\mathbf{b}_{\varepsilon,T}
      +\mathbf{Q}_h\boldsymbol{\varepsilon}_{T,h}.
\end{align*}

Since $\mathbf{P}_h$ is lower triangular with unit
diagonal, it is nonsingular. The forecasting system
can therefore be solved as
\begin{align}
    \mathbf{Y}_{T,h}
    &=\mathbf{P}_h^{-1}
      \bigl(\mathbf{X}_{T,h}\boldsymbol{\beta}
            -\mathbf{b}_{y,T}
            +\mathbf{b}_{\varepsilon,T}\bigr)
      +\mathbf{P}_h^{-1}\mathbf{Q}_h
           \boldsymbol{\varepsilon}_{T,h}.
    \label{eq:forecast_representation}
\end{align}
Conditional on the observed history, the known future
predictors and the fixed model parameters, the
within-horizon innovations are independent Gaussian
variables with covariance
$\sigma_\varepsilon^2\mathbf{I}_h$, under the assumed
exogeneity of the predictors. Since
\eqref{eq:forecast_representation} expresses
the future responses as an affine transformation of
these Gaussian innovations, the joint predictive
distribution is multivariate Gaussian. Its mean and
covariance are
\begin{align*}
    \boldsymbol{\mu}_{T,h}
    &=\mathbf{P}_h^{-1}
      \bigl(\mathbf{X}_{T,h}\boldsymbol{\beta}
            -\mathbf{b}_{y,T}
            +\mathbf{b}_{\varepsilon,T}\bigr),\\
    \boldsymbol{\Sigma}_{T,h}
    &=\sigma_\varepsilon^2
      \mathbf{P}_h^{-1}\mathbf{Q}_h\mathbf{Q}_h^\top
      \mathbf{P}_h^{-\top}.
\end{align*}

The following example illustrates how the components of
the forecasting system are assembled for $h=3$.
\begin{example}[Three-step forecasting]
\label{ex:three_step_forecasting}
Consider forecasting three periods ahead from origin $T$.
The historical response and innovation contributions are
\begin{align*}
    \mathbf{b}_{y,T}
    &=
    \begin{pmatrix}
        \displaystyle\sum_{j=1}^{\infty}
            \pi_j y_{T+1-j}\\[2mm]
        \displaystyle\sum_{j=2}^{\infty}
            \pi_j y_{T+2-j}\\[2mm]
        \displaystyle\sum_{j=3}^{\infty}
            \pi_j y_{T+3-j}
    \end{pmatrix},
    &
    \mathbf{b}_{\varepsilon,T}
    &=
    \begin{pmatrix}
        \displaystyle\sum_{j=1}^{q+sQ}
            \xi_j\varepsilon_{T+1-j}\\[2mm]
        \displaystyle\sum_{j=2}^{q+sQ}
            \xi_j\varepsilon_{T+2-j}\\[2mm]
        \displaystyle\sum_{j=3}^{q+sQ}
            \xi_j\varepsilon_{T+3-j}
    \end{pmatrix}.
\end{align*}
The matrices collecting the within-horizon contributions
are
\begin{align*}
    \mathbf{P}_3
    &=
    \begin{pmatrix}
        1 & 0 & 0\\
        \pi_1 & 1 & 0\\
        \pi_2 & \pi_1 & 1
    \end{pmatrix},
    &
    \mathbf{Q}_3
    &=
    \begin{pmatrix}
        1 & 0 & 0\\
        \xi_1 & 1 & 0\\
        \xi_2 & \xi_1 & 1
    \end{pmatrix},
\end{align*}
where $\xi_j=0$ for $j>q+sQ$. The known future
predictor contribution is
\begin{align*}
    \mathbf{X}_{T,3}\boldsymbol{\beta}
    &=
    \begin{pmatrix}
        \mathbf{x}_{T+1}^\top\\
        \mathbf{x}_{T+2}^\top\\
        \mathbf{x}_{T+3}^\top
    \end{pmatrix}
    \boldsymbol{\beta}.
\end{align*}
Combining these components, the three-step forecasting
system is
\begin{align*}
    \mathbf{P}_3
    \begin{pmatrix}
        Y_{T+1}\\
        Y_{T+2}\\
        Y_{T+3}
    \end{pmatrix}
    &=
    \mathbf{X}_{T,3}\boldsymbol{\beta}
    -\mathbf{b}_{y,T}
    +\mathbf{b}_{\varepsilon,T}
    +\mathbf{Q}_3
    \begin{pmatrix}
        \varepsilon_{T+1}\\
        \varepsilon_{T+2}\\
        \varepsilon_{T+3}
    \end{pmatrix}.
\end{align*}
To illustrate the within-horizon dependence, the
left-hand side of this system expands as
\begin{align*}
    \mathbf{P}_3\mathbf{Y}_{T,3}
    &=
    \begin{pmatrix}
        Y_{T+1}\\
        Y_{T+2}+\pi_1Y_{T+1}\\
        Y_{T+3}+\pi_1Y_{T+2}+\pi_2Y_{T+1}
    \end{pmatrix}.
\end{align*}
Thus, the equation at each horizon involves the
preceding within-horizon responses through the
coefficients $\pi_j$, while historical response
contributions are accounted for separately by
$\mathbf{b}_{y,T}$.

Solving the three-step forecasting system and using
the Gaussian innovation assumption, we obtain the
joint predictive distribution with mean and covariance
\begin{align*}
    \boldsymbol{\mu}_{T,3}
    &=\mathbf{P}_3^{-1}
      \bigl(\mathbf{X}_{T,3}\boldsymbol{\beta}
            -\mathbf{b}_{y,T}
            +\mathbf{b}_{\varepsilon,T}\bigr),\\
    \boldsymbol{\Sigma}_{T,3}
    &=\sigma_\varepsilon^2
      \mathbf{P}_3^{-1}\mathbf{Q}_3\mathbf{Q}_3^\top
      \mathbf{P}_3^{-\top}.
\end{align*}
\end{example}

\section{Stepwise AIC-based order selection}
\label{subsec:supp_stepwise_aic}

Algorithm~\ref{alg:supp_stepwise_aic} provides details of the
stepwise AIC-based order selection procedures AutoARTFIMA
and AutoARTFIMA-X introduced in
Section~\ref{subsec:automatic_selection}.
For each candidate order $\mathbf{o}=(p,q,P,Q)$, the model
parameters are estimated by the conditional Gaussian
maximum-likelihood procedure in
Section~\ref{subsec:conditional_mle}, and its AIC is calculated
using \eqref{eq:artfimax_aic}. All candidate orders use the
same likelihood initialisation, excluded observations and
truncation lag. A candidate whose optimisation fails is
assigned infinite AIC, and previously attempted fits are
retained to avoid repeating the estimation.

The search begins with four initial orders and then considers
changes to the seasonal pair $(P,Q)$ before the regular pair
$(p,q)$. For each pair, individual changes of one unit are
considered before changes to both orders. More precisely,
the ordered sequence of changes within a pair is
\begin{align*}
    \mathcal{D}=\bigl\{&(-1,0),(0,-1),(1,0),(0,1),\\
                     &(-1,-1),(-1,1),(1,-1),(1,1)\bigr\}.
\end{align*}
The ordered list $\mathcal{N}(\mathbf{o})$ consists of the
admissible neighbours obtained by applying $\mathcal{D}$
first to $(P,Q)$ and then to $(p,q)$, leaving the other
pair unchanged. The first neighbour with a strictly
smaller AIC becomes the new current order, and the
search restarts from that order.

\begin{algorithm}[h]
\caption{Stepwise AIC-based selection of regular and seasonal orders}
\label{alg:supp_stepwise_aic}
\begin{algorithmic}[1]
\Require Training responses and exogenous predictors (if any);
         seasonal period $s$; admissible orders $\mathcal{O}$;
         maximum number of attempted orders $M$
\Ensure Selected order $\mathbf{o}_{\star}$ and fitted parameters
         $\widehat{\boldsymbol{\theta}}_{\mathbf{o}_{\star}}$
\State Form the initial orders
       $\mathcal{I}=\{(p_0,q_0,P_0,Q_0),(0,0,0,0),
       (1,0,1,0),(0,1,0,1)\}$,
       where $(p_0,q_0,P_0,Q_0)=(2,2,1,1)$ by default,
       adjusting orders to the admissible bounds
\State Initialise the cache $\mathcal{V}\gets\varnothing$
\ForAll{$\mathbf{v}\in\mathcal{I}$, in the stated order}
    \If{$\mathbf{v}\notin\mathcal{V}$ and $|\mathcal{V}|<M$}
        \State Fit $\mathbf{v}$ by conditional maximum likelihood;
               cache its parameters and
               $A(\mathbf{v})=\operatorname{AIC}(\mathbf{v})$
        \State Set $A(\mathbf{v})=\infty$ if estimation fails;
               $\mathcal{V}\gets\mathcal{V}\cup\{\mathbf{v}\}$
    \EndIf
\EndFor
\If{no order in $\mathcal{V}$ has finite AIC}
    \State \textbf{stop}: no candidate could be fitted
\EndIf
\State $\mathbf{o}\gets
       \arg\min_{\mathbf{v}\in\mathcal{V}}A(\mathbf{v})$
\Repeat
    \State $\textit{improved}\gets\textbf{false}$
    \ForAll{$\mathbf{v}\in\mathcal{N}(\mathbf{o})$,
            in the specified order}
        \If{$\mathbf{v}\notin\mathcal{V}$ and $|\mathcal{V}|<M$}
            \State Fit $\mathbf{v}$ and cache its parameters
                   and AIC; set $A(\mathbf{v})=\infty$
                   if estimation fails
            \State $\mathcal{V}\gets\mathcal{V}\cup\{\mathbf{v}\}$
        \EndIf
        \If{$\mathbf{v}\in\mathcal{V}$ and
             $A(\mathbf{v})<A(\mathbf{o})$}
            \State $\mathbf{o}\gets\mathbf{v}$;
                   $\textit{improved}\gets\textbf{true}$
            \State \textbf{break} and restart the neighbour search
        \EndIf
    \EndFor
\Until{$\textit{improved}=\textbf{false}$}
\State $\mathbf{o}_{\star}\gets\mathbf{o}$
\State \Return $\mathbf{o}_{\star}$ and
       $\widehat{\boldsymbol{\theta}}_{\mathbf{o}_{\star}}$
\end{algorithmic}
\end{algorithm}

\FloatBarrier

\section{Additional material for the applications}

\subsection{Application 1: M5 retail sales}\label{subsec:supp_m5}

Table~\ref{tab:supp_m5_levels} describes the M5 aggregation
levels considered in Section~\ref{subsec:application_m5}.
Each level contains a different grouping of the original
item--store sales data, and each aggregated series is
modelled separately.

\begin{table}[h]
\centering
\small
\caption{Aggregation levels used in the M5 application.
The number of series corresponds to the distinct
aggregated time series at each level.}
\label{tab:supp_m5_levels}
\begin{tabular}{clr}
\toprule
Level & Aggregation & \# Series \\
\midrule
1 & Total sales & 1 \\
2 & State & 3 \\
3 & Store & 10 \\
4 & Category & 3 \\
5 & Department & 7 \\
6 & State $\times$ category & 9 \\
7 & State $\times$ department & 21 \\
8 & Store $\times$ category & 30 \\
9 & Store $\times$ department & 70 \\
\midrule
& Total & 154 \\
\bottomrule
\end{tabular}
\end{table}

\FloatBarrier

\subsection{Application 2: Victorian electricity demand}
\label{subsec:supp_electricity}

\begin{figure}[h]
\centering
\includegraphics[width=0.85\linewidth]{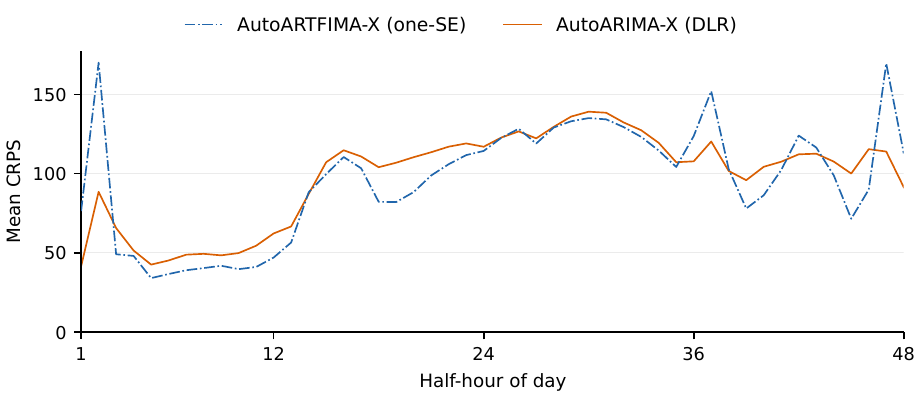}
\caption{Mean CRPS by half-hour of the day for
AutoARTFIMA-X (one-SE) and AutoARIMA-X (DLR) in the
Victorian electricity application. Scores are averaged
over the 16 evaluation days. Both models use the same
32 predictors.}
\label{fig:supp_electricity_intraday_crps}
\end{figure}

Figure~\ref{fig:supp_electricity_intraday_crps} complements
the results in Section~\ref{subsec:application_electricity}
by comparing the mean CRPS of AutoARTFIMA-X (one-SE) and
AutoARIMA-X (DLR) for each half-hour of the day, averaged
over the 16 evaluation days. The relative forecasting
performance varies throughout the day, with neither
method uniformly outperforming the other.

\end{document}